\documentclass[preprint,12pt]{elsarticle}

\usepackage{amsmath,amssymb}
\usepackage{booktabs}
\usepackage{tabularx}
\usepackage{longtable}
\usepackage{array}
\usepackage{seqsplit}
\usepackage{graphicx}
\usepackage{tikz}
\usetikzlibrary{positioning,arrows.meta,calc,fit,backgrounds}
\usepackage{xcolor}
\usepackage[colorlinks=true, allcolors=blue]{hyperref}
\usepackage{cleveref}
\usepackage{natbib}

\usepackage{glossaries}
\makeglossaries

\newacronym{LLM}{LLM}{Large Language Model}
\newacronym{SLM}{SLM}{Small Language Model}
\newacronym{SVLM}{SVLM}{Small Vision Language Model}
\newacronym{VLM}{VLM}{Vision Language Model}
\newacronym{CNN}{CNN}{Convolutional Neural Network}
\newacronym{OCR}{OCR}{Optical Character Recognition}
\newacronym{NLP}{NLP}{Natural Language Processing}
\newacronym{ML}{ML}{Machine Learning}
\newacronym{DL}{DL}{Deep Learning}
\newacronym{PEFT}{PEFT}{Parameter Efficient Fine-Tuning}
\newacronym{XAI}{XAI}{Explainable AI}
\newacronym{PPV}{PPV}{Positive Predictive Value}

\usepackage[section,above,below]{placeins}

\journal{TODO} 

\begin{document}

\begin{frontmatter}

\title{Efficient Phishing Website Detection with Typed Decision Models}

\author[1]{Georg Goldenits}
\author[1]{Sebastian Raubitzek}
\author[3]{Ahmad Mohsin}
\author[3]{Helge Janicke}
\author[2]{Andreas Ekelhart\corref{cor1}}

\cortext[cor1]{Corresponding author}
\ead{aekelhart@sba-research.org}

                
\affiliation[1]{organization = {SBA Research gGmbH}, 
                addressline = {Floragasse 7/5.OG},
                city = {Vienna},
                postcode = {1040},
                state = {Vienna},
                country = {Austria}}

\affiliation[2]{organization = {University of Vienna}, 
                addressline = {Universitätsring 1},
                city = {Vienna},
                postcode = {1010},
                state = {Vienna},
                country = {Austria}}

\affiliation[3]{
    organization={School of Science, Edith Cowan University},
    city={Perth},
    state={Western Australia},
    country={Australia}}

\begin{abstract}
Large language models can detect phishing websites accurately, but they are too slow and costly for security applications that must check every page.
To address this limitation, we propose a two-stage method built on typed decision models, which return probabilities in a single forward pass. 
In the first stage, a decision model answers twelve yes/no questions about indicators of phishing, and a small classifier uses the answer probabilities to compute a phishing score. Pages with a low score are released as benign, and only the remaining pages reach a slower and stronger model. 
We evaluate the method with seven open-weight decision models and the proprietary Jev.  
Our experiments on the Putra dataset show that the first stage alone reaches F1-Scores of 0.92 to 0.97, and the best open-weight models match or exceed Jev. 
When phishing is rare, the first stage passes about one page in ten to the second stage, which improves detection and cuts runtime six- to sevenfold. 
We also test the method on a second, newer dataset (PhreshPhish). Settings fitted on Putra do not transfer and release 19\% to 56\% of the phishing pages, but after the small classifier is retrained on PhreshPhish, the first stage again reaches F1-Scores of 0.92 to 0.95 while the decision model remains unchanged. A test on the filter's scores detects such a shift without labels, and 500 to 1{,}000 labelled pages suffice to adapt the filter. These results suggest that decision-model filters can make phishing detection with language models considerably more efficient, provided that their settings are monitored and refitted when the incoming pages change.
\end{abstract}


\end{frontmatter}

\section{Introduction}
\label{sec:intro}
 
Phishing websites remain one of the most common entry points for credential theft and fraud. The Anti-Phishing Working Group recorded more than 1.1 million unique phishing websites in the second quarter of 2025 alone, a 13\% increase over the previous quarter~\cite{apwg2025q2}. Detection systems have developed from feature-based classifiers on URLs and HTML that are fast but must be retrained as attackers change their pages~\cite{whittaker2010large,le2018urlnet}, to reference-based visual detectors such as Phishpedia~\cite{lin2021phishpedia} and PhishIntention~\cite{liu2022phishintention}, which compare a page's logo or layout with a list of protected brands and achieve very high precision, but miss every brand outside that list~\cite{liu2023dynaphish}.
 
\Glspl{LLM} and multimodal \glspl{LLM} have removed much of that limitation. They recognise brands from their pretraining knowledge, read a page's intent, and explain their verdicts, without phishing-specific training~\cite{koide2024chatphishdetector,lee2024multimodal,liu2024phishllm}. Previous work showed that small, locally hosted language models reach F1-Scores close to proprietary models on HTML and URL input, with the best open model at 0.893 against 0.929 for GPT-5.2~\cite{goldenits2026slm}. The same study exposed two obstacles to deployment. First, analysing one website took several seconds even on powerful GPUs, such as the NVIDIA A100. Second, at realistic phishing prevalence, false positives drove the positive predictive value of every model close to zero, which led the authors of~\cite{goldenits2026slm} to recommend \glspl{LLM} as a second stage behind a pre-filter. Trad and Chehab observed a similar effect for phishing URLs: the F1-Score of a prompted \gls{LLM} fell to 0.59 when only 5\% of the test URLs were phishing~\cite{trad2024prompt}.

A pre-filter for this role has to meet three requirements: it must be cheap enough to run on every page, it must return a score rather than only a label, and it must rarely release phishing pages, because a page that the filter releases is not checked again.
Feature-based classifiers are cheap and return a score, but attackers can design phishing pages that evade them~\cite{kulkarni2025robustness}. Prompted \Glspl{LLM} judge pages well, but they are slow, and when asked how certain they are, they overstate their confidence~\cite{xiong2024uncertainty}.
 
Typed decision models, also called System One models, are a new class of general-purpose models built for fast, structured decisions. A decision model receives a \emph{state} (text, JSON or, for some models, images) together with typed questions: a yes/no question (\emph{Noul}), a choice among named options, or a score on an ordered scale. It returns a probability for every allowed answer in a single forward pass, without generating text. 
The first such model, the proprietary Jev, appeared in September 2026~\cite{typesafe2026jev}, and open-weight models followed within weeks~\cite{cloudflare2026clef,palmer2026kev}.
Open weights matter for phishing detection because pages can be analysed locally, without sending browsing data to a third party, and at a predictable cost~\cite{goldenits2026slm}.

So far, decision models have been tested for phishing mainly on emails~\cite{malik2026jevphishing,sharma2026typedbench}, and neither how well they detect phishing websites nor how they are best asked has been studied systematically.

This paper proposes a two-stage method for phishing website detection that uses a decision model as a pre-filter. The decision model answers twelve yes/no questions about indicators of phishing, derived from an established phishing taxonomy~\cite{alkhalil2021phishing}, and an \Gls{ML} classifier computes a phishing score from these answer probabilities alone, without using the model's own verdict. Only pages with a very low score are released as benign.
Every other page goes to a slower but stronger \Gls{SVLM} for the final verdict. When the incoming pages change, only the classifier and the release threshold are refitted, while the decision model stays unchanged.


We evaluate seven open-weight decision models and the proprietary Jev on two datasets, and compare them with previous work on \glspl{SVLM}~\cite{goldenits2026svlm}. To our knowledge, this is the first systematic evaluation of decision models for phishing website detection.
 
We address four research questions:
\begin{description}
  \setlength{\itemsep}{0pt}\setlength{\parsep}{0pt}\setlength{\parskip}{0pt}
  \item[RQ1] How accurately and how well calibrated do open-weight and proprietary decision models classify phishing websites from a compact summary of the page?
  \item[RQ2] How does the questioning strategy (a single yes/no question, a choice among options, or a set of indicator questions) affect the share of pages a decision model can decide reliably, and how does this share change when phishing is rare?
  \item[RQ3] To what extent does the two-stage method match the detection quality of an \gls{SVLM} that checks every page, and at what runtime and cost?
  \item[RQ4] To what extent can a change in the incoming pages be detected without labels, and how many labelled pages does the filter need to adapt to it?
\end{description}
 Our contributions are \textbf{(i)} a two-stage method for phishing website detection that uses indicator answers as features for a small classifier, releases low-scoring pages as benign and forwards the rest to a stronger model; \textbf{(ii)} the first systematic evaluation of seven open-weight decision models and the proprietary Jev for phishing websites, covering three questioning strategies and calibration; \textbf{(iii)} a comparison with \glspl{SVLM} applied to every page, covering detection quality, runtime and cost, including low phishing prevalence; \textbf{(iv)} an evaluation of frozen filters, covering transfer to new data, shift detection without labels and adaptation with a small labelled sample; and \textbf{(v)} an open benchmark harness and question set for models implementing the common decision-model interface.
 
The remainder of the paper is structured as follows. \Cref{sec:related} reviews related work. \Cref{sec:method} describes the methodology and \Cref{sec:setup} the experimental design. \Cref{sec:results} presents the results and \Cref{sec:deploy} the evaluation of frozen filters, their transfer and their adaptation. \Cref{sec:discussion} discusses implications and limitations, and \Cref{sec:conclusion} presents conclusions and future work.

\section{Related Work}
\label{sec:related}

Our method draws on four lines of work: the detection of phishing websites (\Cref{sec:rw-phishing}), typed decision models (\Cref{sec:rw-tdm}), cascades of a cheap and an expensive model (\Cref{sec:rw-cascade}), and distribution shift (\Cref{sec:rw-shift}).

\subsection{Phishing website detection}
\label{sec:rw-phishing}

\paragraph{Feature-based and reference-based detectors}
Classifiers using URL and page-content features offer inexpensive phishing detection~\cite{whittaker2010large,le2018urlnet}. VisualPhishNet~\cite{abdelnabi2020visualphishnet} and Phishpedia~\cite{lin2021phishpedia} compare website appearance with known brands, while PhishIntention additionally checks for credential-taking intent~\cite{liu2022phishintention}. Their performance illustrates the importance of brand coverage. In the DynaPhish evaluation on DynaPD, Phishpedia achieved 99.86\% precision but only 44.80\% recall. Combining it with DynaPhish, which expands brand knowledge and uses page interaction, increased recall to 74.04\% while retaining 98.97\% precision~\cite{liu2023dynaphish}. KnowPhish further develops brand knowledge through a multimodal knowledge graph~\cite{li2024knowphish}. These systems can thus identify impersonation with high precision, but their coverage depends on the available brand knowledge and page evidence. Adversarial pages can also evade both feature-based and visual detectors~\cite{kulkarni2025robustness}.

\paragraph{LLM-based detectors}
\Glspl{LLM} use knowledge acquired during pretraining to recognise brands beyond a fixed reference list. PhishLLM combines this knowledge with search-based domain verification. On its benchmark of 6{,}000 phishing and 6{,}000 benign pages, its GPT-3.5 implementation achieved 100\% precision and 75.01\% recall~\cite{liu2024phishllm}. Other systems combine screenshot and HTML analysis with domain checks or external brand information~\cite{lee2024multimodal,cao2024phishagent}. ChatPhishDetector achieved 98.7\% precision and 99.6\% recall with GPT-4V on its own website dataset~\cite{koide2024chatphishdetector}. These systems detect phishing well in their own evaluations. Their results cannot be compared directly, because the studies differ in datasets, class ratios, inputs and access to external information. Page content can also carry prompt-injection attacks~\cite{lee2024multimodal}, and multimodal detectors remain vulnerable to adversarial pages~\cite{kulkarni2025robustness}.

\paragraph{Small and open-weight models}
Locally hosted models offer control over data and inference costs. Goldenits et al.\ evaluated 15 open models on truncated HTML and URLs: the best reached an F1-Score of 0.893, while six could not reliably produce valid structured output~\cite{goldenits2026slm}. A subsequent study compared six open-weight \glspl{SVLM} with two frontier models on Putra~\cite{goldenits2026svlm}. With compact JSON summaries, the best \glspl{SVLM} reached F1-Scores of 0.96 to 0.98, with no statistically significant difference from the frontier models. While the textual data input carried the most information, screenshots still added some benefit. However, the positive predictive value fell sharply at realistic phishing prevalence.

\paragraph{Performance when phishing is rare}
PhreshPhish provides a complementary comparison under low phishing prevalence. At a 1\% phishing share and 90\% recall, mean precision was 21.9\% for a linear classifier and 23.4\% for a shallow neural network using URL and HTML features. A fine-tuned GTE-large encoder reached 54.3\%, compared with 41.5\% for a zero-shot \gls{LLM}~\cite{dalton2025phreshphish}. Even the best of them thus raises nearly one false alarm for every phishing page it detects. The comparison also involves different training regimes: the first three models use labelled training data, whereas the \gls{LLM} is evaluated without task-specific training. To address the cost and false-alarm burden of applying an \gls{SVLM} to every page, Goldenits et al.\ proposed releasing clearly benign pages through a cheap pre-filter~\cite{goldenits2026svlm}. Our work evaluates decision models for this role and measures the resulting detection quality, runtime and cost.

\subsection{Typed decision models}
\label{sec:rw-tdm}

Evidence on typed decision models currently comes largely from preprints and vendor reports~\cite{evidence_audit2026}. The most relevant studies concern phishing detection, question design and the reliability of the returned probabilities.

\paragraph{Evidence on phishing}
On 1{,}500 labelled emails, Malik et al.\ found that Jev achieved the highest accuracy (79.7\%) and the lowest calibration error, cost and latency among the four evaluated models~\cite{malik2026jevphishing}. On TypedBench's synthetic phishing emails, Jev reached 98.4\% accuracy, compared with 73.9--77.8\% for the evaluated open \texttt{Kev} decoders and 96.9--99.6\% for general \glspl{LLM} constrained to answer letters~\cite{sharma2026typedbench}. These results concern email classification, and evidence for websites remains limited. The public phishbench repository evaluates 68 phishing and 198 benign pages~\cite{phishbench2026}, the Browser Immune System tests eight synthetic sites and eleven public pages~\cite{mayoral2026bis}, and Cloudflare reports website-classification latency for \texttt{Clef} without accuracy figures~\cite{cloudflare2026changelog}. We extend this evidence through a systematic evaluation of website detection across models and questioning strategies.

\paragraph{Question design and calibration}
\label{sec:rw-prompting}
Question design can substantially change predictions. In TypedBench, rewording the same decision rule changed Jev's accuracy by 24 percentage points and that of the \texttt{Kev} decoders by 12 to 18 points~\cite{sharma2026typedbench}. Other studies show sensitivity to option names~\cite{typesafe_not_errorfree2026} and to adding answer options~\cite{iia_jev2026}. Evidence on asking several questions together is mixed: TypedBench found little interaction~\cite{sharma2026typedbench}, whereas another study reported improvements from related questions~\cite{jevtom2026}. These findings motivate our comparison of a single yes/no question, a choice question and a set of phishing-indicator questions.

The returned probabilities are not always reliable either. TypedBench found most models miscalibrated, and Jev's confidence scores underestimated its accuracy~\cite{sharma2026typedbench}. A separate study found inconsistent probabilities across logically related questions~\cite{beyond_calibration2026}. We test the calibration of every model and measure the errors that our thresholds produce.

\subsection{Cascades and pre-filters}
\label{sec:rw-cascade}

Cascades use an inexpensive model to resolve some inputs and forward the rest to a stronger model. This builds on selective classification, in which a classifier can abstain when confidence is low~\cite{geifman2017selective}. The confidence thresholds require validation because neural-network probabilities can be miscalibrated~\cite{guo2017calibration}.

For phishing websites, Özaslan and Adak place an XGBoost classifier before a proprietary \gls{LLM} and forward about 5\% of pages~\cite{ozaslan2026hybrid}. For judging model outputs, Li et al.\ use Jev before a stronger \gls{LLM}, preserving its accuracy at lower cost~\cite{li2026jevjudge}. TypedBench instead uses Jev as the stronger second stage behind a smaller model on phishing emails~\cite{sharma2026typedbench}. Our method uses the indicator answers of a decision model as features for a small \Gls{ML} classifier. In the release-only design, the first stage releases pages as benign and forwards every remaining page, so all phishing verdicts come from the second stage. We evaluate this design against applying an \gls{SVLM} to every page, including when phishing is rare.

\subsection{Distribution shift}
\label{sec:rw-shift}

Performance can deteriorate when deployment data differ from evaluation data, as documented for malware detection~\cite{pendlebury2019tesseract}. Unrepresentative samples, leakage between training and test sets, and unrealistic class ratios can further distort security evaluations~\cite{arp2022dos}. PhreshPhish addresses these concerns with measures to reduce leakage and test sets with realistic phishing prevalence~\cite{dalton2025phreshphish}. Language-model detectors are affected as well: prompts tuned on Putra performed well there but deteriorated sharply on PhreshPhish~\cite{goldenits2026svlm}.

Such changes can be detected without labels. Rabanser et al.\ found two-sample tests on the outputs of a pretrained classifier effective for detecting distribution shift~\cite{rabanser2019failing}. A detected change does not tell how much the errors of a detector have grown, however. Our evaluation of frozen filters (\Cref{sec:deploy}) examines three things separately: how frozen filters transfer, whether the shift is detected without labels, and how the filter is adapted with a small labelled sample while the decision model stays unchanged.



\section{Methodology}
\label{sec:method}

We propose a two-stage method that uses a decision model to release clearly benign pages and reserves a stronger model for the remaining pages. This section defines the page representation, the questioning strategies, the filtering rules and the way the filter is kept up to date. \Cref{sec:setup} describes how their performance is evaluated.

\subsection{Page representation and cascade architecture}
\label{sec:method-approach}
\label{sec:method-rationale}

The input to Stage~1 is a page's URL and a compact JSON report derived deterministically from its HTML. We use the summarisation procedure of Goldenits et al.~\cite{goldenits2026svlm}: the report records forms and submission targets, resource hosts, page metadata, script summaries and visible text, in that priority order, within a budget of 1{,}000 tokens. The same report is used for every model and questioning strategy.

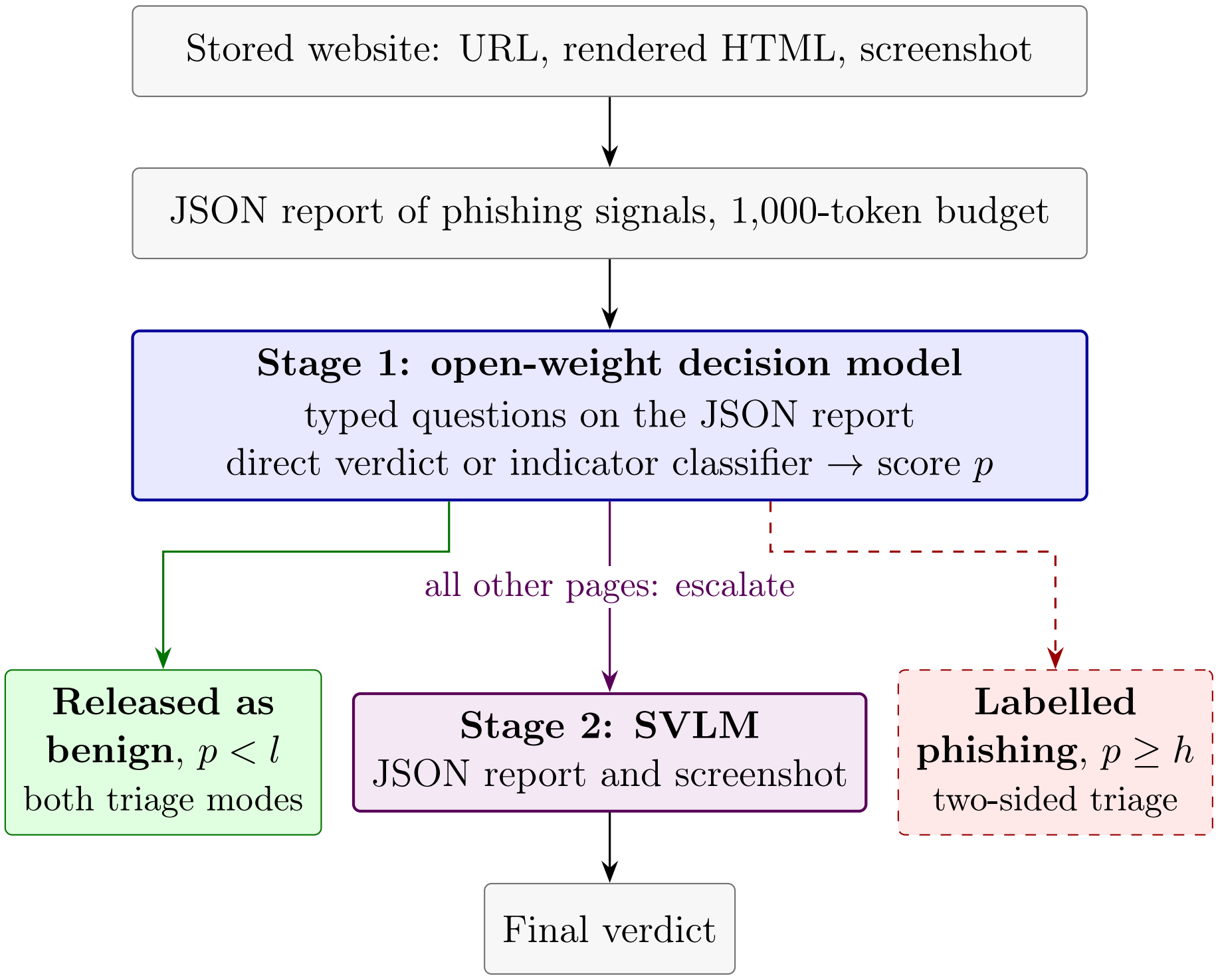
\begin{figure}[t]
  \centering
  \begin{tikzpicture}[
      font=\small,
      node distance=7mm and 3mm,
      box/.style={draw, rounded corners=2pt, align=center, inner sep=5pt, minimum height=9mm},
      plain/.style={box, draw=black!55, fill=black!3},
      stageone/.style={box, draw=blue!60!black, fill=blue!9, thick},
      stagetwo/.style={box, draw=violet!70!black, fill=violet!9, thick},
      benign/.style={box, draw=green!45!black, fill=green!12},
      phish/.style={box, draw=red!60!black, fill=red!9, dashed},
      arr/.style={-{Stealth[length=2.2mm]}, semithick},
      lab/.style={font=\footnotesize, fill=white, inner sep=1.5pt}]
    \node[plain, minimum width=9.5cm] (site) {Stored website: URL, rendered HTML, screenshot};
    \node[plain, minimum width=9.5cm, below=of site] (json) {JSON report of phishing signals, 1{,}000-token budget};
    \node[stageone, minimum width=9.5cm, below=of json] (s1) {\textbf{Stage~1: open-weight decision model}\\[1pt] typed questions on the JSON report\\ direct verdict or indicator classifier $\rightarrow$ score $p$};
    \node[stagetwo, below=19mm of s1] (s2) {\textbf{Stage~2: SVLM}\\ JSON report and screenshot};
    \node[benign, left=of s2] (benign) {\textbf{Released as}\\ \textbf{benign}, $p < l$\\ {\footnotesize both triage modes}};
    \node[phish, right=of s2] (phish) {\textbf{Labelled}\\ \textbf{phishing}, $p \ge h$\\ {\footnotesize two-sided triage}};
    \node[plain, below=of s2] (verdict) {Final verdict};
    \draw[arr] (site) -- (json);
    \draw[arr] (json) -- (s1);
    \draw[arr, violet!70!black] (s1.south) -- node[lab, pos=0.45] {all other pages: escalate} (s2.north);
    \draw[arr, green!45!black] (s1.south) ++(-1.6,0) |- ++(0,-5mm) -| (benign.north);
    \draw[arr, red!60!black, dashed] (s1.south) ++(1.6,0) |- ++(0,-5mm) -| (phish.north);
    \draw[arr] (s2) -- (verdict);
  \end{tikzpicture}
  \caption{Two-stage pipeline. Stage~1 uses the URL and JSON report to obtain a score $p$, either directly or through a classifier over indicator probabilities. In both triage modes, it releases pages with $p < l$ as benign. In two-sided triage it also labels pages with $p \ge h$ as phishing (dashed), whereas in release-only triage these pages are escalated as well. All other pages go to Stage~2; SVLMs add the screenshot when available, while the decision-model alternative uses text only.}
  \label{fig:pipeline}
\end{figure}

The decision model returns probabilities over predefined answers without generating an explanation. These answers provide either a direct phishing score or features for a small classifier. Stage~1 compares the resulting score with a release threshold. Pages below the threshold are released as benign, and every other page is escalated to Stage~2 (\Cref{fig:pipeline}). The second stage receives the same report and URL, supplemented by a screenshot when one is available. We also evaluate a text-only decision model as Stage~2.

This design concentrates the more expensive inference on a subset of pages. Open-weight models allow local processing and fixed model versions, while typed answers avoid the structured-output parsing failures encountered with some generative models~\cite{goldenits2026slm,goldenits2026svlm}. We treat the returned probabilities as scores and test their calibration and the filtering errors they lead to. The decision model itself remains unchanged when the downstream classifier or release threshold is refitted.

\subsection{Questioning strategies and indicator aggregation}
\label{sec:method-strategies}

All questions follow the definition and taxonomy of \cite{alkhalil2021phishing}, covering deceptive impersonation and technical deceptions that induce harmful actions, including credential or data theft and malware delivery. This scope is also reflected in the APWG definition~\cite{apwg2026q2}. The questions were written without inspecting pages from either dataset and fixed before evaluation. We use one canonical wording throughout, so the sensitivity of the answers to paraphrased questions is outside the scope of this study. \ref{app:questions} gives the complete questions and answer criteria.

We compare three strategies (\Cref{tab:strategies}). \textbf{S1} asks a single yes/no question, called a \emph{Noul} in the decision-model interface, and uses the probability of \emph{yes} as its score. \textbf{S2} asks for a Choice among \emph{phishing}, \emph{legitimate} and \emph{insufficient evidence}, with the same criteria for phishing and legitimate as S1. Its score is the probability of \emph{phishing}, and the probability assigned to insufficient evidence is not renormalised away. S2 therefore changes both the answer format and the available options, and its abstention option is also evaluated as a triage signal of its own.

\textbf{S3} asks twelve yes/no indicator questions together with the S1 question in one request. The indicators cover five groups of evidence: brand impersonation, psychological pressure, sensitive-data collection, suspicious URLs and hosts, and technical subterfuge (\Cref{tab:indicators}). They describe evidence observable in the JSON report rather than specific brands or attack instances.

S3 yields two distinct predictions. The \emph{S3 verdict} is the probability returned for the co-asked S1 question, and comparing it with S1 shows whether the accompanying questions change the verdict. The \emph{S3 classifier} instead uses the twelve indicator probabilities as features to predict the label, without the co-asked verdict as an input, so that it can exploit combinations of indicators that the verdict leaves unused. \Cref{sec:setup-fitting} describes how it is fitted and selected.

\begin{table}[t]
\centering
\small
\caption{Questioning strategies. Every strategy receives the same URL and JSON report. S3 provides both a direct verdict and twelve features for a downstream classifier.}
\label{tab:strategies}
\begin{tabularx}{\linewidth}{@{}p{1.6cm}XX@{}}
\toprule
Strategy & Questions in one request & Phishing score \\
\midrule
S1 & One yes/no phishing question & Probability of yes \\
S2 & One Choice: phishing, legitimate, insufficient evidence & Probability of phishing \\
S3 & Twelve indicator questions and the S1 question & Co-asked verdict, or classifier output from the twelve indicators \\
\bottomrule
\end{tabularx}
\end{table}

\begin{table}[t]
\centering
\small
\caption{S3 indicator questions and the elements of the phishing framework of \cite{alkhalil2021phishing} each operationalises.}
\label{tab:indicators}
\begin{tabularx}{\linewidth}{@{}p{4.3cm}X@{}}
\toprule
Framework element & Indicators \\
\midrule
Deceptive phishing: spoofed websites & \texttt{brand\_\allowbreak{}domain\_\allowbreak{}mismatch}, \texttt{links\_\allowbreak{}to\_\allowbreak{}claimed\_\allowbreak{}brand} \\
Psychological triggers & \texttt{urgency}, \texttt{reward\_\allowbreak{}bait} \\
Valuables acquisition: fake web forms & \texttt{requests\_\allowbreak{}sensitive\_\allowbreak{}data}, \texttt{shell\_\allowbreak{}page}, \texttt{form\_\allowbreak{}offsite} \\
URL and host-name obfuscation & \texttt{brand\_\allowbreak{}in\_\allowbreak{}url\_\allowbreak{}not\_\allowbreak{}domain}, \texttt{suspicious\_\allowbreak{}url\_\allowbreak{}shape}, \texttt{ip\_\allowbreak{}or\_\allowbreak{}thirdparty\_\allowbreak{}host} \\
Technical subterfuge: obfuscation and malware & \texttt{obfuscated\_\allowbreak{}scripts}, \texttt{download\_\allowbreak{}prompt} \\
\bottomrule
\end{tabularx}
\end{table}

\subsection{Filtering rules and operating targets}
\label{sec:method-triage}

Let $p$ denote the phishing score. For stand-alone classification, a page is labelled phishing if $p\ge t$, where $t$ is a decision cut-off. In the main cascade, \emph{release-only triage} releases a page as benign if $p<l$ and escalates it otherwise, so Stage~1 never issues a phishing verdict in this mode. A missing Stage~2 output is counted as phishing, so that a failed second-stage request cannot release a page as benign.

The release threshold is chosen against a phishing miss target $m$: the fraction of phishing pages released by Stage~1. On the data used to select the threshold, we choose the highest $l$ whose observed miss rate is at most $m$, thereby releasing as many pages as possible under that empirical constraint. The principal targets are 1\% and 2\%, and a 5\% target is a sensitivity analysis. Meeting the target on these data does not guarantee the same miss rate on new pages. We therefore evaluate frozen thresholds on unseen pages and report confidence intervals for their miss rates.

As a comparison, \emph{two-sided triage} also labels high-scoring pages as phishing. It releases pages with $p<l$, labels those with $p\ge h$ as phishing, and escalates the band $[l,h)$, with $l\le t\le h$. At low phishing prevalence, even a small false-positive rate can make these direct phishing labels unreliable. Release-only triage leaves all phishing verdicts to Stage~2. The evaluation includes both modes.

\subsection{Monitoring and adaptation}
\label{sec:method-adaptation}

The classifier and the release threshold are fitted to labelled pages, so they have to be checked when the incoming pages change. The method provides for this in two steps, neither of which changes the decision model. First, the Stage~1 scores are monitored without labels: a two-sample test compares the scores of recent pages with those of a reference sample and raises an alarm when the two distributions differ~\cite{rabanser2019failing}. Second, after an alarm, a small sample of recent pages is labelled, the S3 classifier, where one is used, is retrained, and the release threshold is refitted. Retraining takes seconds, because the stored answers of the decision model are reused. \Cref{sec:setup-shift} describes how we evaluate both steps.

\section{Experimental Setup and Evaluation Protocol}
\label{sec:setup}

This section describes the datasets, the models and the evaluation protocol. \ref{app:protocol-details} provides further details on data preparation, triage rules and statistical procedures.

\subsection{Study design and datasets}
\label{sec:setup-overview}
\label{sec:method-data}

Our evaluation comprises three phases. \textbf{Phase~A} compares
Stage~1 models and questioning strategies (RQ1, RQ2).
\textbf{Phase~B} evaluates selected cascades against their contributing component models (RQ3).
Both phases use Putra development data.
\textbf{Phase~C} evaluates frozen configurations on held-out
Putra pages, followed by transfer, shift detection and
limited-label adaptation on PhreshPhish (RQ4).
\Cref{tab:study-data} summarises the data used in each phase.

\begin{table}[t]
\centering
\small
\caption{Data subsets and experimental roles. The cascade mix
is drawn from the Putra holdout.}
\label{tab:study-data}
\begin{tabularx}{\linewidth}{
@{}>{\raggedright\arraybackslash}p{3.0cm}
>{\raggedright\arraybackslash}p{3.1cm}
>{\raggedright\arraybackslash}X@{}}
\toprule
Subset & Pages & Experimental role \\
\midrule
Putra development
& 2{,}632
& Phases~A--B: model comparison, fitting, threshold selection
and cascade evaluation \\
Putra holdout
& 6{,}160 reserved; 6{,}154 evaluated
& Phase~C: frozen Stage~1 evaluation \\
Putra cascade mix
& 3{,}460
& Phase~C: frozen cascades on 3{,}114 benign and
346 phishing pages \\
PhreshPhish sample
& 2{,}500, balanced
& Phase~C: transfer, within-dataset refitting, shift detection
and limited-label adaptation \\
\bottomrule
\end{tabularx}
\end{table}

\paragraph{Putra}
Putra provides URLs, rendered HTML and screenshots~\cite{putra2023dataset}.
We reuse the cleaning and split of Goldenits et
al.~\cite{goldenits2026svlm}. The development subset contains
1{,}298 phishing and 1{,}334 benign pages. 
These are the pages of the earlier SVLM evaluation, so we can compare our results with its stored predictions page by page.
The holdout is reserved for Phase~C. Its cascade mix includes all 3{,}114 benign pages and 346 randomly sampled phishing pages, giving a 10\% phishing share.

\paragraph{PhreshPhish}
We use a balanced sample of 2{,}500 pages from PhreshPhish~\cite{dalton2025phreshphish}. These pages provide
URLs and HTML but no screenshots, so cascade evaluations use
text-only second stages. Frozen transfer retains Putra-trained
classifiers and thresholds unchanged. Within-dataset evaluation
refits them on PhreshPhish, whereas limited-label adaptation
restricts the labelled fitting sample and evaluates on the
remaining pages.

\label{sec:method-ethics}
All evaluations use stored pages from public datasets. 
Open-weight inference runs locally, while proprietary baselines use external services. 

\subsection{Models and comparison conditions}
\label{sec:method-models}
\label{sec:method-baselines}

We evaluate seven open-weight decision models:
\texttt{d1:3b}~\cite{liquidAI2026d1},
\texttt{d3:4b} and \texttt{d3:27b}~\cite{vllm2026d3},
\texttt{tev1:4b}~\cite{togetherAI2026tev1},
\texttt{clef-flash:9b}~\cite{cloudflare2026clef},
\texttt{nimble-v3:9b}~\cite{bespoke2026nimble}, and
\texttt{kev:9b-q8\_0}~\cite{palmer2026kev}.
The proprietary reference is Jev
(\texttt{jev-1.14.0})~\cite{typesafe2026jev}.
Within each questioning strategy, all decision models receive
identical page representations and questions. We run each
model--strategy combination once per page and keep the
decision-model weights fixed. Model identifiers and configurations are documented in \ref{app:models}.

For the generative baselines, we reuse predictions from
Goldenits et al.~\cite{goldenits2026svlm} on the same pages and
JSON reports. On Putra, these cover six open-weight \Glspl{SVLM} and
two frontier models using text, screenshots or both. On
PhreshPhish, they cover the three best-performing \Glspl{SVLM} using
text only. The models are listed in
\ref{app:baseline-configurations}. Because a screenshot is additional evidence, we state with every result which inputs a model received.

Each cascade is compared with its Stage~2 model applied to
every page and with its Stage~1 filter alone. The latter
classifies released pages as benign and all remaining pages
as phishing. We construct cascade predictions by combining
the stored predictions for each page, retaining the observed
dependencies between the stages' errors. Generative second stages use the original prompt from Goldenits et al.~\cite{goldenits2026svlm}. On
Putra, \Gls{SVLM} second stages receive the JSON report, URL and
screenshot, decision-model second stages receive text only.
On PhreshPhish, all second stages receive text only.
Missing Stage~2 predictions are classified as phishing.

\subsection{Fitting, selection and frozen evaluation}
\label{sec:setup-fitting}
\label{sec:method-phaseB}

We fit seven downstream classifiers to the S3 indicator probabilities without hyperparameter tuning. Stratified five-fold cross-validation produces one prediction per page from a classifier trained without that page.

For Phase~A, the decision-model stand-alone classification, we search thresholds from 0 to 1 in steps of 0.001 and report both the threshold maximising F1-Score and the default $t=0.5$. Phase~A thresholds and triage bands are selected and evaluated on the same pages, so these results are optimistic. Out-of-fold classifier predictions do not remove this optimism, because the threshold and the classifier are still chosen on the same data. For Phase~B, release thresholds are selected on four folds and applied to the fifth. The configurations themselves are still chosen from the development results. Phase~C tests the selected filters on a separate holdout.

For the separate within-PhreshPhish experiments, cascade thresholds are selected and evaluated by cross-validation on PhreshPhish. These results show what the filters achieve after refitting, and we report them separately from frozen transfer.

\paragraph{Cascade selection}
To compare inference runtimes on the same hardware, we first consider configurations evaluated on an NVIDIA T4 GPU. From their Pareto front of F1-Score and runtime, we select the configuration with the highest F1-Score, the one with the highest F1-Score without a trained downstream classifier, and the smallest model reaching F1-Score $\ge 0.9$. Two references complete the set, the open-weight model with the highest F1-Score regardless of hardware and Jev. All filters use release-only triage with miss targets of 1\% and 2\%. 

Using the results of Goldenits et al.~\cite{goldenits2026svlm}, we select as \Gls{SVLM} second stages the models with the highest F1-Score with screenshots on Putra and on PhreshPhish and the two models that fit within 16\,GB, with a frontier model as a reference. The decision model with the highest F1-Score provides a text-only alternative and labels pages at its cross-validated classification threshold. The selected models are identified with the cascade results.

\paragraph{Frozen evaluation}
Phase~C evaluates two filters: one using a trained S3 classifier and one using direct-verdict probabilities. We fit the S3 classifier on all 2{,}632 development pages and select both filters' release thresholds using these data. The classifier and thresholds then remain unchanged for evaluation on the Putra holdout and transfer to PhreshPhish. Full cascades are evaluated on a smaller subset of the Putra pages used for Stage~1 evaluation (\Cref{tab:study-data}).

\subsection{Metrics and statistical analysis}
\label{sec:method-metrics}
\label{sec:setup-metrics}

We report precision, recall and F1-Score, supplemented by accuracy, MCC~\cite{matthews1975comparison} and ROC curves. Cascade evaluation also measures the fraction of phishing pages released by Stage~1 and the fraction of all pages escalated.

We report results at the observed phishing share and estimate performance at phishing shares $\pi$ of 10\% and 1\%. The estimates hold the observed true-positive and false-positive rates fixed, giving
\begin{equation}
\mathit{PPV}(\pi)=\frac{\mathit{TPR}\,\pi}{\mathit{TPR}\,\pi+\mathit{FPR}\,(1-\pi)}.
\label{eq:ppv}
\end{equation}
Escalation rates and final cascade metrics are calculated from the corresponding class-conditional rates using the same prevalence weights.

We assess calibration using reliability diagrams~\cite{vancalster2019calibration} and ECE~\cite{guo2017calibration}, and report Brier scores~\cite{brier1950verification} for the final phishing probabilities. Paired comparisons use 95\% bootstrap confidence intervals for differences in F1-Score and exact McNemar tests with Holm correction. For Phase~A, the selected thresholds remain fixed during bootstrapping. We report Clopper--Pearson confidence intervals~\cite{clopper1934use} for frozen-filter miss rates.

\subsection{Runtime and cost measurement}
\label{sec:setup-runtime}

We run open-weight decision models from Ollama with deterministic inference on an NVIDIA T4 with 16\,GB, except \texttt{d3:27b}, which runs on an A100 with 40\,GB. Phase~B SVLM runtimes are measured on an L40S. In Phase~C, Stage~1 and \texttt{gemma4:12b} run on an L4, and the larger second-stage models run on an A100. Direct runtime comparisons use the same GPU type. Jev's API latency is reported separately.

We measure inference time per request and discard the first request of each run as warm-up. Timings exclude page retrieval, rendering and HTML preprocessing. Downstream classifiers take milliseconds per page and are also excluded. We report mean, median and 95th-percentile time per page, total time and throughput.

Cascade runtime is computed from separately measured analysis runs, accounting for the fraction of pages reaching Stage~2. Frozen-cascade estimates use T4 measurements for Stage~1 and the Phase~C Stage~2 measurements reported in \Cref{tab:deploy-cascade}. For local inference, we report GPU hours by hardware type and the hourly price ratios at which competing configurations have equal cost.

\subsection{Shift detection and adaptation protocol}
\label{sec:setup-shift}

\paragraph{Label-free monitoring}
We compare two monitors using frozen Stage~1 outputs: an escalation-rate monitor and a two-sample Kolmogorov--Smirnov test~\cite{rabanser2019failing}. The escalation-rate monitor flags windows whose escalation fraction falls outside binomial control limits around the Putra reference rate. The Kolmogorov--Smirnov test compares the window's score distribution with a Putra reference sample. Both use a nominal false-alarm level of 1\% per window. We evaluate them offline on windows of 25--500 pages at phishing shares of 49\%, 10\% and 1\%. False-alarm rates are estimated on windows drawn from one half of the Putra development pages, whose other half provides the reference sample, and detection rates on PhreshPhish. We do not measure the detection delay or the cumulative false alarms of continuous monitoring.

\paragraph{Adaptation with labelled pages}
We compare threshold refitting alone with retraining the S3 classifier followed by threshold refitting. Both procedures reuse stored decision-model outputs and keep the decision model fixed. Each run uses a resampled balanced set of $n=50$--$1{,}000$ labelled PhreshPhish pages, with $n/2$ pages from each class. We evaluate the adapted filter on the remaining pages.

The naive refit selects a threshold that satisfies the empirical miss target on the labelled sample. The conservative rule requires the one-sided 95\% Clopper--Pearson upper bound on that sample's miss rate to fall below the target. We report miss rates on the evaluation pages, the proportion of runs exceeding the target and the fraction of pages escalated. The conservative rule gives a statistical guarantee only if the classifier and the threshold are fitted on separate data, the search over candidate thresholds is accounted for, and future pages follow the same distribution as the labelled sample. The sample-size calculation for the conservative rule is given in \ref{app:recovery-bound}.

\section{Results}
\label{sec:results}

Phases~A and~B compare decision-model filters and cascades on 2{,}632 Putra development pages, including 1{,}298 phishing pages (49.3\%). Phase~A cut-offs and triage thresholds are selected and assessed on these pages. S3 classifiers produce out-of-fold predictions, and Phase~B uses cross-validated release thresholds, as described in \Cref{sec:setup-fitting}. The choice of configurations is still based on these pages. Reported confidence intervals are 95\% bootstrap intervals with the selected cut-off held fixed. Results at 10\% and 1\% phishing are projections from the observed per-class rates. \Cref{sec:deploy} evaluates frozen configurations and transfer to PhreshPhish. \ref{app:results} reports the complete results for all models, strategies and operating points.

\subsection{Detection quality, calibration and efficiency}
\label{sec:res-rq1}
\label{sec:res-rq2}

Differences between models are larger than differences between verdict formats. With S1, \texttt{d3:27b} reaches an F1-Score of 0.969, followed by Jev at 0.953 (\Cref{tab:results-model-summary}). Among the models up to 9b parameters, \texttt{d3:4b}, \texttt{clef-flash:9b} and \texttt{kev:9b-q8\_0} reach 0.910 to 0.928, while \texttt{d1:3b} reaches only 0.800. Model size alone does not explain this order: the 4b-parameter \texttt{d3:4b} ranks above all three 9b models, whereas within the D3 family the 27b model gains a further 0.041. Paired McNemar tests distinguish \texttt{d3:27b} from Jev and Jev from every smaller open model (Holm-corrected $p<0.001$).

The three verdict formats yield F1-Scores within 0.013 of each other for every model, and S1 and the co-asked S3 verdict agree on at least 96.5\% of the page labels. The only significant paired difference is a lower F1-Score of S2 for \texttt{clef-flash:9b} (Holm-corrected $p=0.005$), so asking the twelve indicator questions alongside the verdict leaves the verdict largely unchanged.

Using the indicator probabilities as classifier features improves detection considerably more. CatBoost raises the F1-Score from 0.928 to 0.953 for \texttt{d3:4b}, from 0.912 to 0.963 for \texttt{clef-flash:9b} and from 0.800 to 0.916 for \texttt{d1:3b}, and paired comparisons favour the indicator classifier over S1 for every model except \texttt{d3:27b}, whose small gain is not significant. CatBoost gives the highest F1-Score of the seven classifiers for all models except \texttt{d3:27b}, where XGBoost reaches 0.975 against 0.972 (\Cref{tab:app-combiners}), and we use CatBoost for all models to keep them comparable.

These scores are competitive with the generative baselines that Goldenits et al.~\cite{goldenits2026svlm} evaluated on the same pages. With S1, the strongest models up to 9b parameters match the two \Glspl{SVLM} that fit within 16\,GB (both 0.925), \texttt{clef-flash:9b} with CatBoost reaches 0.963 against 0.959 for \texttt{muse-glimmer:30b}, and \texttt{d3:27b} with S1 reaches 0.969 against 0.966 for \texttt{gpt-5.6-sol}. The comparison is not fully like for like, because the \Glspl{SVLM} also receive screenshots, whereas the decision models are scored at a cut-off selected on the same pages.

\begin{table}[!tbp]
\centering
\footnotesize
\setlength{\tabcolsep}{3pt}
\caption{Detection and calibration on the Putra development pages. S1 F1-Score is shown at the default and selected cut-offs, with 95\% bootstrap intervals for the latter. S3 uses out-of-fold CatBoost predictions and an F1-Score-selected cut-off. Cut-off and classifier selection use development results. ECE and Brier scores refer to S1.}
\label{tab:results-model-summary}
\begin{tabular}{@{}lccccc@{}}
\toprule
Model & S1 F1-Score@0.5 & S1 F1-Score selected & S3 CatBoost F1-Score & ECE & Brier \\
\midrule
\texttt{d3:27b} & 0.968 & 0.969 {\scriptsize[.962, .976]} & 0.972 & 0.011 & 0.026 \\
\texttt{d3:4b} & 0.925 & 0.928 {\scriptsize[.917, .937]} & 0.953 & 0.033 & 0.061 \\
\texttt{clef-flash:9b} & 0.886 & 0.912 {\scriptsize[.901, .923]} & 0.963 & 0.180 & 0.108 \\
\texttt{kev:9b-q8\_0} & 0.890 & 0.910 {\scriptsize[.899, .920]} & 0.947 & 0.142 & 0.095 \\
\texttt{nimble-v3:9b} & 0.569 & 0.889 {\scriptsize[.876, .901]} & 0.948 & 0.272 & 0.225 \\
\texttt{tev1:4b} & 0.849 & 0.862 {\scriptsize[.846, .875]} & 0.936 & 0.073 & 0.116 \\
\texttt{d1:3b} & 0.648 & 0.800 {\scriptsize[.784, .815]} & 0.916 & 0.144 & 0.180 \\
\midrule
\texttt{jev-1.14.0} (API) & 0.944 & 0.953 {\scriptsize[.944, .961]} & 0.961 & 0.085 & 0.053 \\
\bottomrule
\end{tabular}
\end{table}

Calibration varies widely across the decision models. The D3 models have the lowest S1 calibration errors (ECE of 0.011 and 0.033), whereas several other models need a cut-off far from 0.5. For \texttt{nimble-v3:9b}, moving the cut-off from 0.5 to 0.042 raises the F1-Score from 0.569 to 0.889, so a cut-off of 0.5 cannot be assumed and each model needs its own. The CatBoost probabilities, in contrast, are well calibrated, with an ECE of at most 0.015 on the development pages.

Permutation importance identifies three leading indicators on Putra, namely brand--domain mismatch, pages that consist of little more than a login or data-entry step, and requests for sensitive data, although their order differs between models (\Cref{fig:res-indicators}, top). These scores show which inputs the fitted classifier relies on, not how accurately the decision model answers each question.

The abstention option of S2 is a weak triage signal. At a similar escalation rate, escalating the pages whose phishing probability lies closest to the model's cut-off keeps more accurate labels for every model than escalating only the pages answered with \emph{insufficient evidence} (\Cref{tab:app-s2rules}).

\begin{figure}[!tbp]
  \centering
  \includegraphics[width=0.85\linewidth]{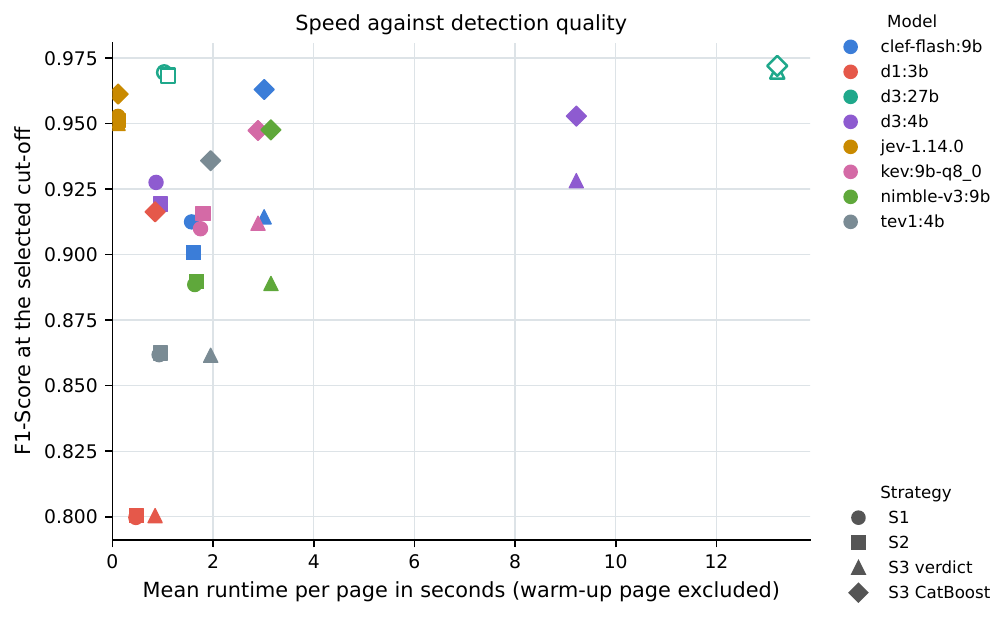}
  \caption{Mean runtime per page (warm-up page excluded) against F1-Score at the selected cut-off. S3 \Gls{ML} classifiers share the runtime of the S3 request. Hollow markers: \texttt{d3:27b}, which ran on an A100 instead of a T4, so its runtime is not directly comparable.}
  \label{fig:res-speed}
\end{figure}

On an NVIDIA T4, S1 takes 0.47\,s per page for \texttt{d1:3b}, about 0.9\,s for the 4b models and 1.6 to 1.8\,s for the 9b models, which corresponds to 34 to 128 pages per minute, and \texttt{d3:4b} combines the highest S1 F1-Score on the T4 with the second-shortest runtime (\Cref{fig:res-speed}). \texttt{d3:27b} needs about 30\,GB of memory and takes 1.03\,s per page on an A100, and Jev answers in 0.11\,s through its API, so neither runtime is comparable with the T4 measurements.

The indicator questions add runtime, and how much depends on the model. S2 adds at most 10\% to the S1 runtime, whereas S3 takes 1.7 to 2.1 times as long for five open models and 10.6 and 12.8 times as long for \texttt{d3:4b} and \texttt{d3:27b}, so the gain of an indicator classifier has to be weighed against this extra time.

\subsection{Release-only triage}
\label{sec:res-triage}

When phishing is rare, false positives strongly reduce the precision of phishing labels. For \texttt{d3:4b} with S1, precision falls from 0.892 on the development pages to 0.485 at a projected 10\% phishing share and 0.079 at 1\%, and even \texttt{d3:27b} with CatBoost reaches only 0.247 at 1\% (\Cref{tab:res-prevalence}). These projections keep each class's detection rate fixed, and they show that a high F1-Score on balanced data does not justify labelling pages as phishing without a second check.

Two-sided triage performs well at the observed class balance, where CatBoost configurations decide at least 90.8\% of the pages while 95\% of the kept labels are correct (\Cref{tab:res-triage}). Bands selected at that balance, however, do not keep the precision of phishing labels high at 1\% prevalence. Released pages behave differently: Stage~1 releases the same share of phishing pages at every prevalence, and as phishing becomes rarer, these make up an ever smaller part of the released pages. We therefore focus on release-only triage, which releases low-scoring pages as benign and forwards all others to a second decision, and ask how many pages it has to escalate for a given miss target.

\Cref{tab:results-triage-summary} reports this trade-off for the filters selected for cascade evaluation. At 10\% phishing and a 1\% miss target, \texttt{clef-flash:9b} with CatBoost releases 79\% of all pages and escalates the other 20.7\%, of which 47.9\% are phishing. At the same prevalence, \texttt{d3:4b} with S1 escalates 24.5\% at a 2\% miss target and \texttt{d3:27b} with S1 16.7\% at a 1\% target, so with an indicator classifier a 9b model comes close to the much larger model.

\begin{table}[!tbp]
\centering
\footnotesize
\setlength{\tabcolsep}{4pt}
\caption{Release-only operating points for the five filters selected for cascade evaluation. Sent is the percentage of all pages escalated, and phishing among sent is the percentage of escalated pages that are phishing. Prevalence projections use the development per-class rates. The miss targets are empirical selection criteria. Phase~B subsequently evaluates cross-validated thresholds, so its escalation rates can differ slightly.}
\label{tab:results-triage-summary}
\begin{tabular}{@{}llrrrr@{}}
\toprule
Model & Strategy & $m$ (\%) & \shortstack{Sent\\at 10\%} & \shortstack{Sent\\at 1\%} & \shortstack{Phishing among sent\\at 1\%} \\
\midrule
\texttt{clef-flash:9b} & S3 CatBoost & 1 & 20.7 & 12.9 & 7.7 \\
 & & 2 & 16.8 & 8.6 & 11.4 \\
\texttt{d3:4b} & S1 & 1 & 37.0 & 30.8 & 3.2 \\
 & & 2 & 24.5 & 17.2 & 5.7 \\
\texttt{d1:3b} & S3 CatBoost & 1 & 36.5 & 30.2 & 3.3 \\
 & & 2 & 28.2 & 21.2 & 4.6 \\
\texttt{d3:27b} & S1 & 1 & 16.7 & 8.5 & 11.7 \\
 & & 2 & 13.7 & 5.2 & 18.8 \\
\texttt{jev-1.14.0} & S1 & 1 & 36.4 & 30.1 & 3.3 \\
 & & 2 & 25.1 & 17.8 & 5.5 \\
\bottomrule
\end{tabular}
\end{table}

At 1\% prevalence, \texttt{clef-flash:9b} with CatBoost escalates 12.9\% of the pages at the 1\% miss target and 8.6\% at the 2\% target, so Stage~2 processes about one page in eight to twelve, of which only 7.7\% to 11.4\% are phishing. Raising this share to 20\% would require releasing 3.9\% of the phishing pages. \texttt{d3:27b} with CatBoost enriches the escalated pages more, sending 4.6\% of all pages with 21.2\% phishing at a 2\% target (\Cref{tab:res-releaseonly}), but its S3 requests take far longer, so the escalation rate alone should not decide the choice of Stage~1.

We set thresholds by the share of phishing pages that is missed, not by the share of phishing among the released pages. The latter is small whenever phishing is rare, even if many phishing pages are missed. The pages that Stage~1 escalates are also not a random sample, so Stage~2 has to be evaluated on exactly these pages. The cascade evaluation below combines the predictions of both stages page by page.

An upper threshold, above which Stage~1 labels a page as phishing itself, can reduce escalation further if these labels are precise enough. At 10\% prevalence, the development data suggest that this works for several configurations. At 1\%, a phishing-label precision of 90\% needs a false-positive rate so low that the approximately 1{,}300 benign pages per dataset cannot confirm it for any configuration. We therefore use release-only triage for the main cascades.

\subsection{Cascade detection quality and efficiency}
\label{sec:res-rq4}

Phase~B evaluates the selected filters with generative and decision-model second stages. The \emph{best filter}, \texttt{clef-flash:9b} with S3 CatBoost, and the \emph{smallest filter}, \texttt{d1:3b} with S3 CatBoost, use trained indicator classifiers. The \emph{direct filter}, \texttt{d3:4b} with S1, uses verdict probabilities and fits only its release threshold. The \emph{large filter}, \texttt{d3:27b} with S1, and Jev with S1 provide additional references. Model selection follows \Cref{sec:setup-fitting}.

At the observed 49.3\% phishing share, the best filter sends about half of the pages to Stage~2. With a 2\% miss target, its cascades reach F1-Scores of 0.969 with \texttt{gemma4:31b}, 0.970 with \texttt{muse-glimmer:30b} and 0.970 with \texttt{gpt-5.6-sol}, against 0.934, 0.959 and 0.966 for the same models on all pages. The cascades gain because Stage~1 releases many benign pages that the second stage would have flagged, while nearly all phishing pages still reach the second stage, although a phishing page is missed if either stage misses it.

At a projected 1\% phishing share, the best filter with the 2\% target escalates 8.3\% of the pages, and its cascades raise the F1-Score of every evaluated SVLM by more than half (\Cref{tab:results-cascade-summary}), for \texttt{muse-glimmer:30b} from 0.214 to 0.393 and for \texttt{gpt-5.6-sol} from 0.259 to 0.424. The best filter alone, counting every escalated page as phishing, reaches only 0.210, so the cascade is better than either of its stages. Even so, fewer than half of the pages that these cascades flag at 1\% prevalence are phishing.

\begin{table}[!tbp]
\centering
\footnotesize
\setlength{\tabcolsep}{3pt}
\caption{Selected Putra cascades at a projected 1\% phishing share and a 2\% miss target. All pages applies Stage~2 to every page. Hours are estimated total inference time per 1{,}000 pages from separately measured stage times. Stage~1 uses a T4, except the large filter (A100) and Jev (API). SVLM second stages use an L40S, \texttt{d3:27b} an A100 and \texttt{gpt-5.6-sol} an API. Filter names are defined in the text. Complete results, including 1\% miss targets, other prevalence projections and cost components, appear in \Cref{tab:res-cascade,tab:res-cascade-more}. Best: \texttt{clef-flash:9b} with S3 CatBoost, direct: \texttt{d3:4b} with S1, smallest: \texttt{d1:3b} with S3 CatBoost, large: \texttt{d3:27b} with S1.}
\label{tab:results-cascade-summary}
\begin{tabular}{@{}llrrrr@{}}
\toprule
Stage~1 & Stage~2 & \multicolumn{2}{c}{F1-Score} & Sent (\%) & Hours \\
\cmidrule(lr){3-4}
 & & All pages & Cascade & & \\
\midrule
Best & \texttt{gemma4:31b} & 0.130 & 0.343 & 8.3 & 2.03 \\
Best & \texttt{muse-glimmer:30b} & 0.214 & 0.393 & 8.3 & 1.75 \\
Best & \texttt{gemma4:12b} & 0.117 & 0.314 & 8.3 & 1.57 \\
Best & \texttt{qwen3.5:9b} & 0.121 & 0.309 & 8.3 & 1.70 \\
Best & \texttt{gpt-5.6-sol} & 0.259 & 0.424 & 8.3 & 0.99 \\
Best & \texttt{d3:27b} & 0.331 & 0.437 & 8.3 & 0.86 \\
\midrule
Direct & \texttt{d3:27b} & 0.331 & 0.370 & 17.5 & 0.29 \\
Smallest & \texttt{d3:27b} & 0.331 & 0.426 & 22.1 & 0.30 \\
Large & \texttt{muse-glimmer:30b} & 0.214 & 0.331 & 6.0 & 0.95 \\
Jev & \texttt{d3:27b} & 0.331 & 0.342 & 16.2 & 0.08 \\
\bottomrule
\end{tabular}
\end{table}

A different operating point shifts this balance. Requiring at least 20\% phishing among the escalated pages at 1\% prevalence reduces escalation to 4.7\% and raises the F1-Score to 0.473 with \texttt{muse-glimmer:30b} and 0.509 with \texttt{gpt-5.6-sol}, but it releases about twice as much phishing as the 2\% operating point, so the higher F1-Score comes at the price of more missed phishing pages.

Filtering also reduces the estimated inference time. At 1\% prevalence, the best filter with \texttt{muse-glimmer:30b} takes 1.75 hours per 1{,}000 pages, against 10.96 hours for the SVLM on every page, and with \texttt{gemma4:31b} 2.03 against 14.33 hours, a six- and sevenfold reduction. At the observed class balance, where more pages reach Stage~2, the saving falls to about 40\%. These estimates combine separately measured stages, with the filter on a T4 and the SVLM on an L40S (\Cref{sec:setup-runtime}). For \texttt{gpt-5.6-sol}, the Stage~2 API charges fall from \$22.90 to \$1.91 per 1{,}000 pages at 1\% prevalence, not counting the local Stage~1 inference.

The text-only \texttt{d3:27b} is the strongest second stage at the 2\% miss target and 1\% prevalence. Behind the best filter, it reaches an F1-Score of 0.437 against 0.331 on all pages while processing only 8.3\% of them, and behind the smallest filter it reaches 0.426 while processing 22.1\%. In the latter configuration, its A100 use falls from 0.29 to 0.06 GPU hours per 1{,}000 pages, plus 0.24 T4 hours for the filter. Used the other way round, as Stage~1 in front of \texttt{muse-glimmer:30b}, \texttt{d3:27b} ends at 0.331, exactly its F1-Score on all pages, so the SVLM adds nothing. The large model is therefore better placed behind a cheaper filter than in front of the SVLM.

Smaller SVLM second stages benefit as well. Behind the best filter, \texttt{gemma4:12b} and \texttt{qwen3.5:9b} reach F1-Scores of 0.314 and 0.309 at 1\% prevalence, against 0.117 and 0.121 on all pages, and both exceed the frontier model on all pages (0.259) although each fits within 16\,GB. This gain depends on the trained indicator classifier, because behind the direct filter \texttt{gemma4:12b} reaches only 0.182 (\Cref{tab:res-cascade-more}).
The deployment implications are discussed in \Cref{sec:disc-deploy}.

Jev offers a different quality--runtime trade-off. At the 2\% target and 1\% prevalence it escalates 16.2\% of pages, compared with 8.3\% for the best filter, and produces lower cascade F1-Scores for the evaluated second stages. With \texttt{d3:27b}, the values are 0.342 and 0.437. Jev's lower API latency nevertheless produces a shorter estimated cascade time in this comparison. The open indicator filter detects better and sends fewer pages to Stage~2, whereas Jev's shorter time comes from a hosted service and is not comparable with our local measurements.

\begin{figure}[!tbp]
  \centering
  \includegraphics[width=\linewidth]{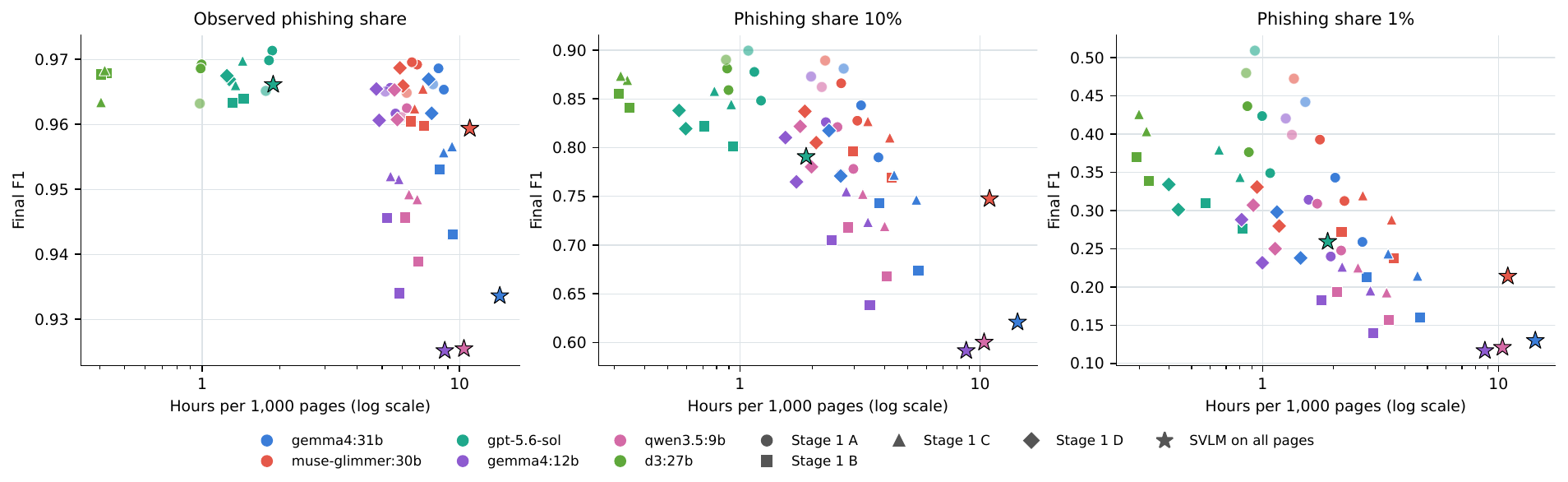}
  \caption{Runtime per 1{,}000 pages (log scale) against final F1-Score at the observed phishing share (top), at 10\% (middle) and at 1\% (bottom). Colour identifies the Stage 2 model and marker shape the Stage 1 filter (best, direct, smallest, large). Stars show Stage 2 applied to all pages. Lighter markers use the rule with at least 20\% phishing among sent pages. Jev cascades are reported in Table 6. \Cref{tab:results-cascade-summary}.}
  \label{fig:res-cascade}
\end{figure}

\label{sec:res-summary}
On the development pages, release-only filtering with indicator questions reduces both the workload of the second stage and its false positives. These results rest on classifiers and thresholds fitted to the same data. \Cref{sec:deploy} examines whether the selected settings retain their performance on unseen Putra pages and how they behave after transfer to PhreshPhish.

\section{Frozen evaluation, transfer and adaptation}
\label{sec:deploy}

This section addresses RQ4 through frozen evaluation on Putra, transfer to PhreshPhish and adaptation with limited labels. The two selected filters are \texttt{clef-flash:9b} with S3 CatBoost (the \emph{best filter}) and \texttt{d3:4b} with S1 (the \emph{direct filter}). The fitted CatBoost classifier and both filters' thresholds remain unchanged for the frozen evaluations. \ref{sec:method-phaseC} records the configurations, numerical thresholds and hardware.

\subsection{Frozen performance on unseen Putra pages}
\label{sec:res-deploy}

On the 6{,}154 evaluated Putra holdout pages, both frozen filters perform as on the development pages. At their frozen classification cut-offs, the direct and best filters reach F1-Scores of 0.927 and 0.963 (development: 0.928 and 0.963), and their phishing release rates stay close to the 1\% and 2\% targets (\Cref{tab:deploy-filter-misses}). The upper confidence limits lie above the targets in all four cases, however, so we cannot rule out that the true miss rates exceed them.

\begin{table}[!tbp]
\centering
\small
\caption{Phishing release rates for frozen Stage~1 filters on the 6{,}154 evaluated Putra holdout pages. Targets were selected on the development data. Intervals are 95\% Clopper--Pearson intervals. Their upper limits exceed the corresponding targets in all four cases.}
\label{tab:deploy-filter-misses}
\begin{tabular}{@{}lrrc@{}}
\toprule
Filter & Target (\%) & Phishing released (\%) & 95\% interval (\%) \\
\midrule
Direct & 1 & 1.12 & 0.78--1.56 \\
Direct & 2 & 2.14 & 1.65--2.72 \\
Best & 1 & 0.89 & 0.59--1.29 \\
Best & 2 & 1.78 & 1.34--2.31 \\
\bottomrule
\end{tabular}
\end{table}

Full cascades are evaluated on the 3{,}460-page subset containing 3{,}114 benign and 346 phishing pages (\Cref{tab:deploy-cascade}). At the 2\% miss target, the best filter escalates 15.5\% of this subset, compared with 23.2\% for the direct filter. At a projected 1\% prevalence, these shares fall to 7.2\% and 15.8\%. The SVLM cascades then require an estimated 1.25--2.03 hours per 1{,}000 pages, compared with 6.4 hours for \texttt{gemma4:12b} on all pages using an L4 and 11.4 hours for \texttt{muse-glimmer:30b} using an A100. 

The choice of second stage is a trade-off between F1-Score and recall. The text-only \texttt{d3:27b} gives the highest F1-Score and the shortest estimated runtime for every filter and target. Behind the best filter at the 2\% target, it reaches 0.895 at 10\% and 0.478 at 1\% prevalence in 0.86 hours per 1{,}000 pages, against 0.891 and 0.448 for \texttt{muse-glimmer:30b}. Its final recall, however, is 0.962, against 0.977 for \texttt{muse-glimmer:30b} and 0.980 for \texttt{gemma4:12b}. On the same escalated pages, \texttt{muse-glimmer:30b} catches every phishing page that \texttt{d3:27b} catches and 5 to 6 more (\ref{app:frozen-comparisons}). Since the models differ in architecture as well as in input, this recall advantage cannot be attributed to the screenshot alone.

\begin{table}[!tbp]
\centering
\small
\caption{Frozen cascades on the 3{,}460-page Putra traffic subset, containing 3{,}114 benign and 346 phishing pages. Results at 10\% use this subset directly, while results at 1\% are prevalence projections. Target denotes the Stage~1 miss target. Hours are estimated inference time per 1{,}000 pages at 1\% prevalence, combining T4 Stage~1 measurements with Stage~2 measurements on an L4 (\texttt{gemma4:12b}) or A100 (\texttt{muse-glimmer:30b} and \texttt{d3:27b}). Bold marks the highest F1-Score or recall and the lowest escalation or runtime. Escalated pages without a Stage~2 result count as phishing.}
\label{tab:deploy-cascade}
\setlength{\tabcolsep}{3pt}
\begin{tabular}{@{}lllcccccc@{}}
\toprule
 & & & \multicolumn{2}{c}{Sent (\%)} & & \multicolumn{2}{c}{F1-Score} & Hours \\
\cmidrule(lr){4-5}\cmidrule(lr){7-8}
Filter & Target & Stage~2 & 10\% & 1\% & Recall & 10\% & 1\% & at 1\% \\
\midrule
Direct & 1\% & \texttt{gemma4:12b}       & 36.2 & 29.9 & 0.983 & 0.714 & 0.188 & 2.16 \\
Direct & 1\% & \texttt{muse-glimmer:30b} & 36.2 & 29.9 & 0.980 & 0.811 & 0.289 & 3.66 \\
Direct & 2\% & \texttt{gemma4:12b}       & 23.2 & 15.8 & 0.974 & 0.770 & 0.241 & 1.25 \\
Direct & 2\% & \texttt{muse-glimmer:30b} & 23.2 & 15.8 & 0.971 & 0.830 & 0.322 & 2.03 \\
Best & 1\% & \texttt{gemma4:12b}                & 18.6 & 10.5 & \textbf{0.988} & 0.829 & 0.312 & 1.47 \\
Best & 1\% & \texttt{muse-glimmer:30b}          & 18.6 & 10.5 & 0.986 & 0.855 & 0.357 & 2.00 \\
Best & 2\% & \texttt{gemma4:12b}                & \textbf{15.5} & \textbf{7.2} & 0.980 & 0.868 & 0.389 & 1.27 \\
Best & 2\% & \texttt{muse-glimmer:30b}          & \textbf{15.5} & \textbf{7.2} & 0.977 & 0.891 & 0.448 & 1.62 \\
\midrule
Direct & 1\% & \texttt{d3:27b}           & 36.2 & 29.9 & 0.965 & 0.856 & 0.375 & 0.33 \\
Direct & 2\% & \texttt{d3:27b}           & 23.2 & 15.8 & 0.960 & 0.857 & 0.381 & \textbf{0.29} \\
Best & 1\% & \texttt{d3:27b}                    & 18.6 & 10.5 & 0.968 & 0.868 & 0.398 & 0.87 \\
Best & 2\% & \texttt{d3:27b}                    & \textbf{15.5} & \textbf{7.2} & 0.962 & \textbf{0.895} & \textbf{0.478} & 0.86 \\
\bottomrule
\end{tabular}
\end{table}

This subset contains all benign holdout pages and enough randomly drawn phishing pages for a 10\% phishing share, which resembles screened traffic and keeps the number of pages that reach Stage 2 manageable.

\subsection{Transfer and refitting on PhreshPhish}
\label{sec:res-phreshphish}

\begin{figure}[!tbp]
\centering
\includegraphics[width=0.9\linewidth]{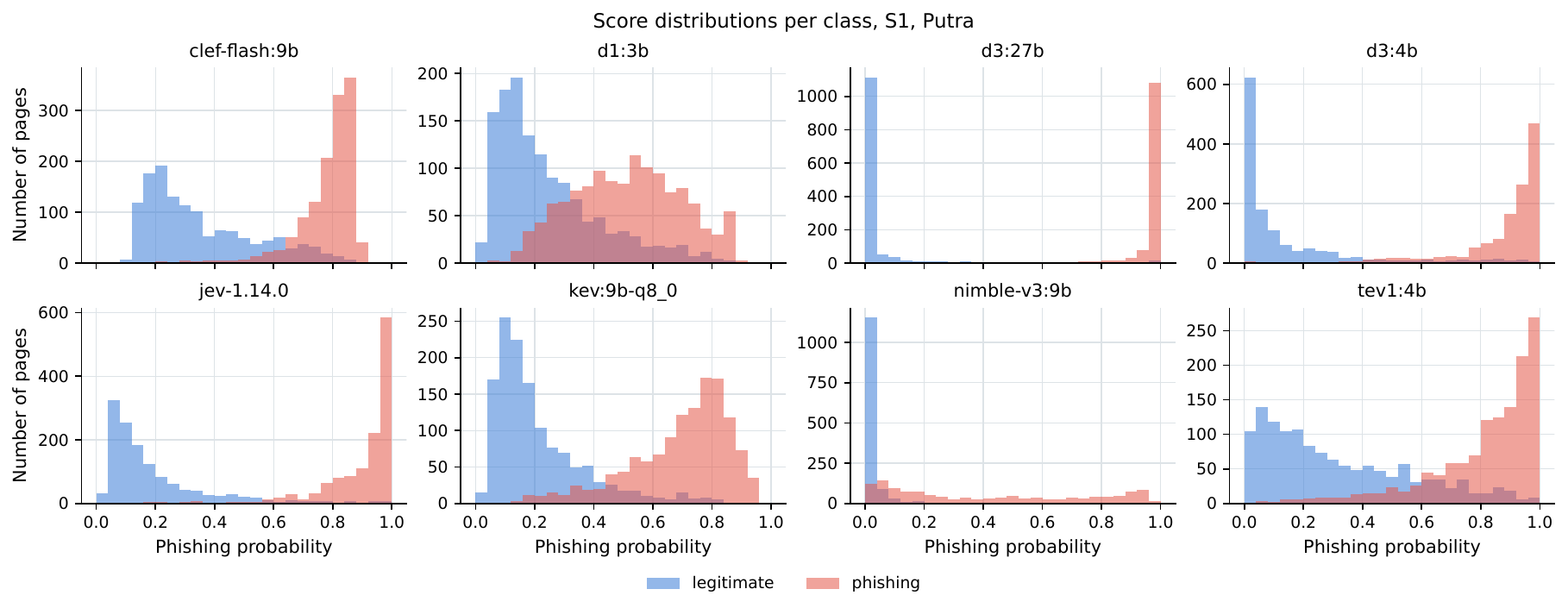}\\[2mm]
\includegraphics[width=0.9\linewidth]{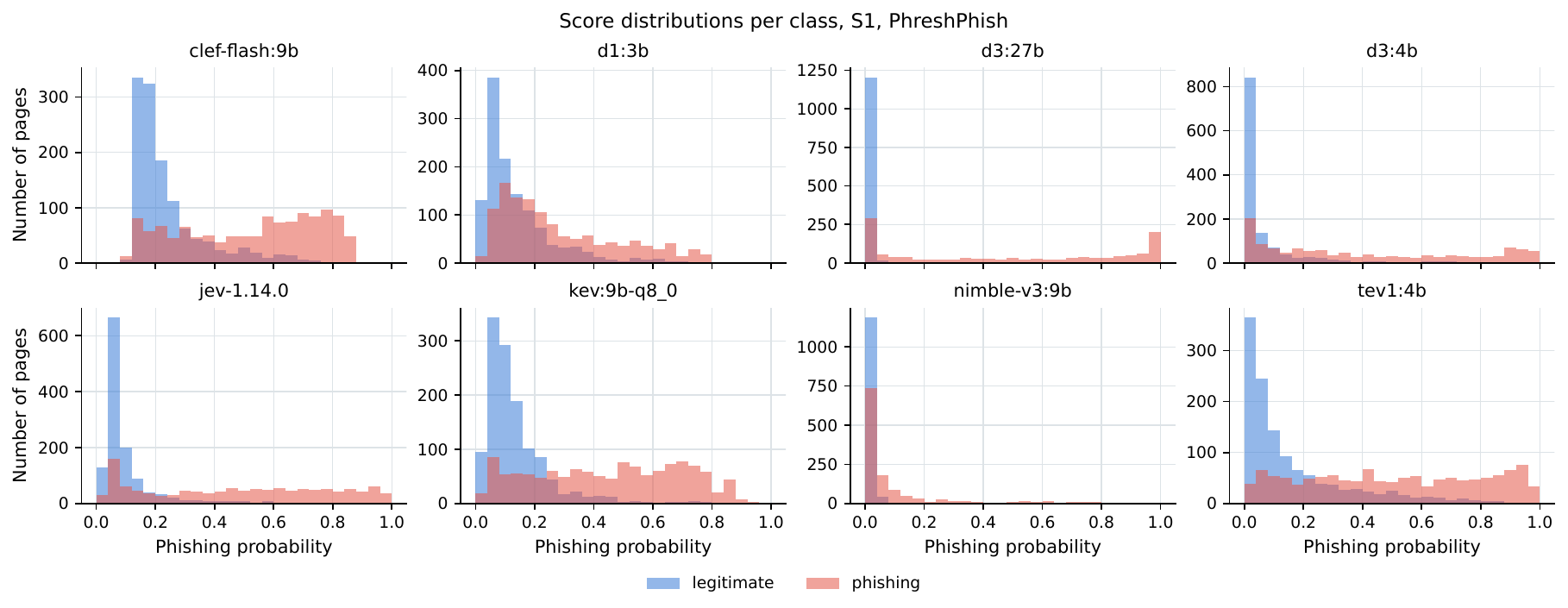}
\caption{S1 score distributions per class on Putra (top) and on PhreshPhish (bottom), one panel per model. Blue: benign pages, red: phishing pages. On PhreshPhish, many phishing pages receive low scores, so cut-offs and thresholds set on Putra no longer separate the classes.}
\label{fig:shift-distributions}
\end{figure}

Applied unchanged to PhreshPhish, the filters lose much of their detection performance. Unchanged S1 classification cut-offs give F1-Scores of 0.548--0.694. Thresholds selected for a 1\% miss target on Putra release 18.6--36.3\% of phishing pages with S1 and 41.5--55.8\% with Putra-trained CatBoost classifiers. \Cref{tab:res-transfer} reports the complete model comparison. \Cref{fig:shift-distributions} shows the reason for the S1 results: on PhreshPhish, the models give many phishing pages a low score, so cut-offs and thresholds that were set on Putra no longer separate the classes.

\begin{table}[!tbp]
\centering
\footnotesize
\setlength{\tabcolsep}{2pt}
\caption{Transfer from Putra to PhreshPhish. ``Within'': fitted on PhreshPhish (\Gls{ML} classifiers out of fold). ``Putra'': cut-off, release threshold and \Gls{ML} classifier fitted on Putra and applied unchanged. Released: percentage of PhreshPhish phishing pages released by a threshold selected for a 1\% miss target on Putra. Bold: best value per column among the open models.}
\label{tab:res-transfer}
\begin{tabular}{@{}lccccccc@{}}
\toprule
 & \multicolumn{3}{c}{S1} & \multicolumn{4}{c}{S3 CatBoost} \\
\cmidrule(lr){2-4}\cmidrule(lr){5-8}
 & F1-Score & F1-Score & Released & F1-Score & ROC AUC & F1-Score & Released \\
Model & within & Putra & (\%) & within & Putra & Putra & (\%) \\
\midrule
\texttt{d3:27b}        & \textbf{0.888} & 0.645 & 36.3 & \textbf{0.951} & \textbf{0.895} & 0.505 & 55.8 \\
\texttt{d3:4b}         & 0.778 & 0.590 & 29.5 & 0.936 & 0.861 & 0.456 & 49.7 \\
\texttt{clef-flash:9b} & 0.783 & 0.561 & 29.0 & 0.943 & 0.847 & 0.537 & 45.3 \\
\texttt{kev:9b-q8\_0}  & 0.806 & \textbf{0.694} & 20.9 & 0.941 & 0.778 & 0.445 & 45.9 \\
\texttt{nimble-v3:9b}  & 0.731 & 0.555 & 19.0 & 0.936 & 0.859 & \textbf{0.543} & \textbf{41.5} \\
\texttt{tev1:4b}       & 0.777 & 0.590 & \textbf{18.6} & 0.927 & 0.794 & 0.485 & 49.8 \\
\texttt{d1:3b}         & 0.724 & 0.548 & 30.2 & 0.922 & 0.810 & 0.381 & 45.0 \\
\midrule
\texttt{jev-1.14.0} (API) & 0.806 & 0.594 & 27.0 & 0.931 & 0.778 & 0.534 & 44.7 \\
\bottomrule
\end{tabular}
\end{table}

\begin{figure}[!tbp]
\centering
\includegraphics[width=0.85\linewidth]{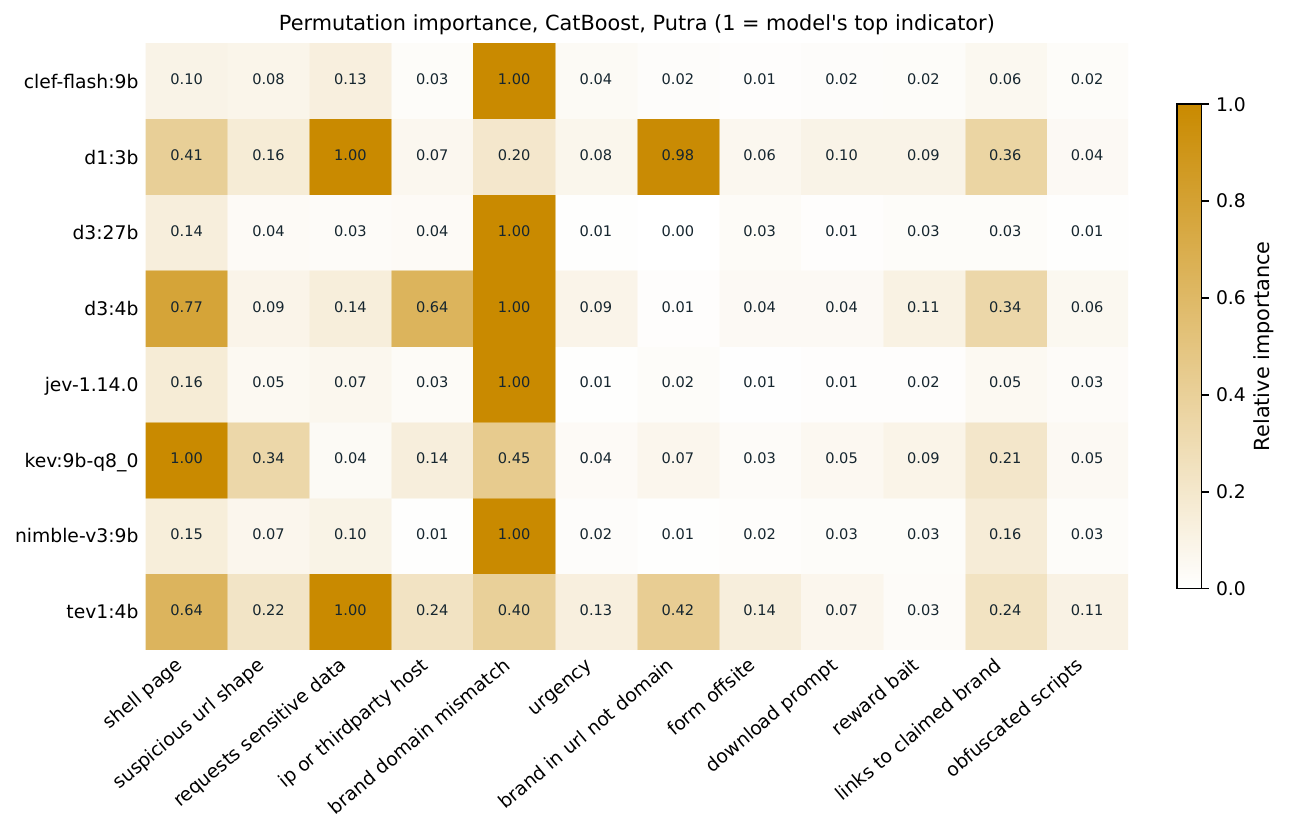}\\[2mm]
\includegraphics[width=0.85\linewidth]{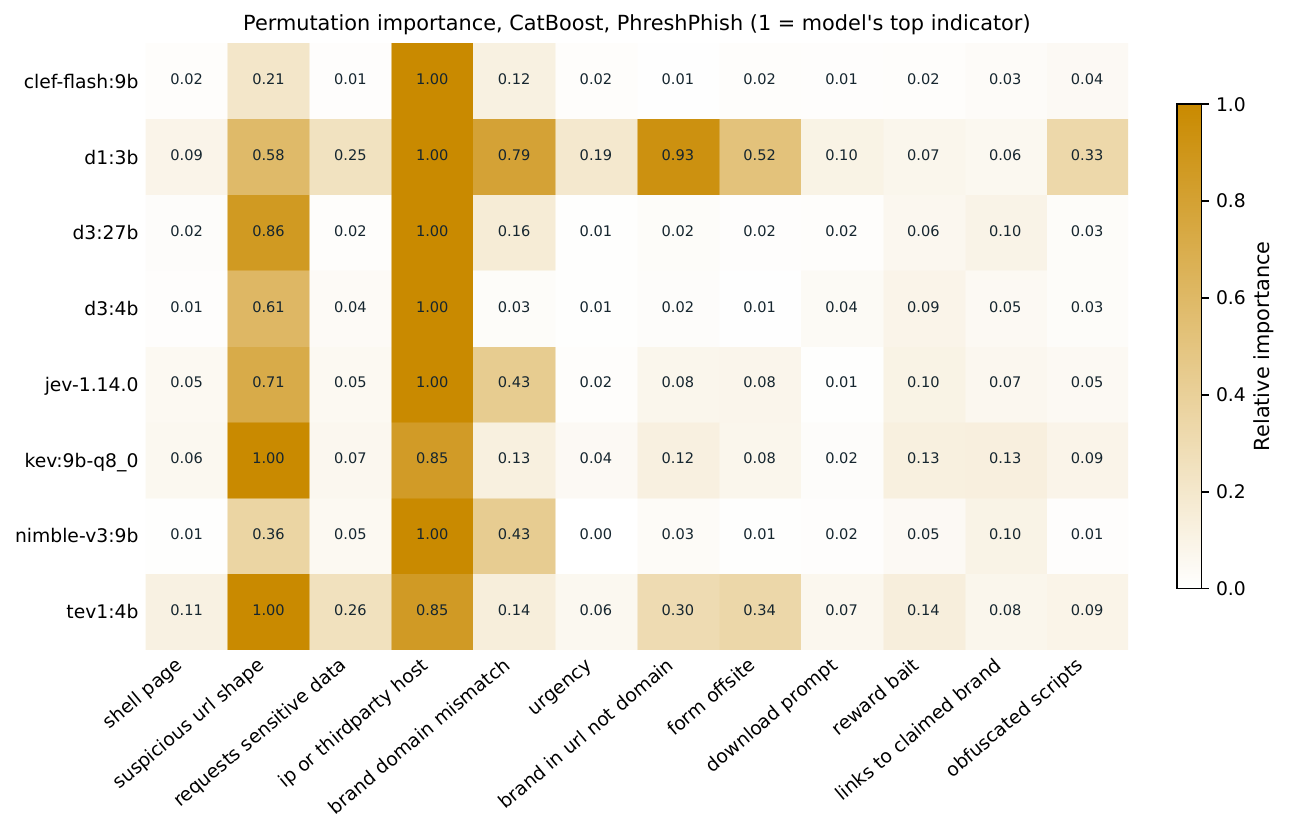}
\caption{Permutation importance of the twelve S3 indicators for CatBoost on Putra (top) and, after retraining, on PhreshPhish (bottom), per model and on held-out folds. Each model's most important indicator is scaled to 1. The classifiers rely on different indicators on the two datasets.}
\label{fig:res-indicators}
\label{fig:res-indicators-phreshphish}
\end{figure}

Refitting on PhreshPhish separates the two kinds of Stage~1 score. With cut-offs selected on PhreshPhish, S1 still reaches only 0.72 to 0.81 for the models up to 9b parameters, whereas CatBoost classifiers trained and evaluated out of fold on PhreshPhish reach 0.922 to 0.943, and 0.951 for \texttt{d3:27b} (\Cref{tab:res-phreshphish}). At a projected 1\% prevalence and a 2\% miss target, these CatBoost filters escalate 16\% to 26\% of the pages, against 75\% to nearly 100\% for S1. The verdict of the smaller models does not recover from the shift, whereas their indicator answers remain informative, and only the classifier and the threshold fitted to Putra have to be refitted. The retrained classifiers rely on different indicators (\Cref{fig:res-indicators}): on Putra, brand--domain mismatch dominates, whereas on PhreshPhish indicators of the hosting and of the URL lead for most models.

Refitted cascades on PhreshPhish use text-only second stages. With the best filter at the 2\% target, \texttt{gemma4:31b} reaches an F1-Score of 0.860 at the observed class balance, against 0.865 on all pages, and at a projected 1\% prevalence filtering raises its F1-Score from 0.483 to 0.546 while cutting the runtime to one fifth. The text-only SVLMs, however, miss 23\% to 42\% of the phishing pages, so that at the observed class balance the best filter alone reaches a higher F1-Score (0.922) than its cascade with \texttt{gemma4:31b}. Whether a second stage pays off therefore depends on how well it detects phishing and on how rare phishing is.

\subsection{Shift monitoring and adaptation with limited labels}
\label{sec:res-monitor-adapt}

The shift can be detected from small windows of unlabelled pages by monitoring the distribution of the filter's scores. With frozen S1 outputs, the Kolmogorov--Smirnov test detects the shift in at least 92\% of 100-page windows at every evaluated phishing share, with false alarms in at most 2.6\% of the windows drawn from held-out Putra development pages. For CatBoost at low prevalence, detection reaches at least 87\% for every open model with 200-page windows and 100\% with 500-page windows. The escalation-rate monitor is less reliable, because its control limits rest on an escalation rate estimated from only a few hundred reference pages, and it raises false alarms in up to 74\% of the large in-distribution windows for \texttt{clef-flash:9b} with CatBoost.

Adaptation reduces misses, but how many pages the adapted filter still releases depends on which components are refitted (\Cref{tab:recovery-summary}). Adjusting thresholds alone with 500 balanced labelled pages brings average misses close to the 1\% target while still escalating 86--90\% of pages. Retraining the S3 classifier as well, using 1{,}000 labelled pages, reduces escalation to 41\% at the 1\% target and 28\% at the 2\% target. The naive procedure nevertheless exceeds the miss target in two fifths of repeated runs.

\begin{table}[!tbp]
\centering
\small
\caption{Adaptation on PhreshPhish using balanced labelled samples. Performance is evaluated on the remaining pages. Phishing released is the reported miss rate, and escalation is projected to a 1\% phishing prevalence. The procedures follow \Cref{sec:setup-shift}.}
\label{tab:recovery-summary}
\setlength{\tabcolsep}{4pt}
\begin{tabularx}{\linewidth}{@{}Xrrrr@{}}
\toprule
Procedure & Labels & \shortstack{Miss target\\(\%)} & \shortstack{Phishing\\released (\%)} & \shortstack{Escalated\\(\%)} \\
\midrule
Naive threshold refit & 500 & 1 & 1.0--1.2 & 86--90 \\
Naive classifier and threshold refit & 1{,}000 & 1 & 0.9 & 41 \\
Naive classifier and threshold refit & 1{,}000 & 2 & 1.9 & 28 \\
Conservative classifier and threshold refit & 500 & 2 & 0.6 & 57 \\
\bottomrule
\end{tabularx}
\end{table}

The conservative procedure reduces the observed misses at the cost of more escalation. With 500 balanced labelled pages at the 2\% target, it releases 0.6\% of the phishing pages and escalates 57\% of all pages, and with 1{,}000 labelled pages it also keeps the 1\% target, releasing 0.3\% while escalating 66\%. A guarantee for new pages requires more than this (\Cref{sec:setup-shift}). In both procedures the decision model stays unchanged and the downstream classifier trains in seconds, but the adapted filter escalates far more pages than on Putra.

\makeatletter\let\savedsecFB\@fb@secFB \let\@fb@secFB\relax\makeatother
\section{Discussion}
\makeatletter\let\@fb@secFB\savedsecFB\makeatother
\label{sec:discussion}

The results show that decision models work as an inexpensive first stage for phishing detection, as long as their thresholds are fitted to the data at hand. We discuss three points: what the indicator questions add, how to divide the work between the two stages, and how to keep the filter valid when the pages change.

\subsection{The role of decision-model filtering}
\label{sec:disc-quality}

Indicator questions help mainly because they give a downstream classifier more information. Changing the verdict format makes little difference, whereas using the twelve indicator probabilities as features substantially improves most models, and the limited effect of co-asked questions on the verdict agrees with the Jev results in TypedBench~\cite{sharma2026typedbench}. An indicator answer can be a useful feature without being correct, however: we show that the answers improve detection, not that each answer is right.

How the scores should be used depends on how rare phishing is. A model that performs well on balanced data can still have low precision when benign pages far outnumber phishing pages. Release-only triage avoids this problem, because Stage~1 only reduces the workload and a second model makes every phishing decision. Its target is the share of phishing pages that Stage~1 releases, which has to be measured directly, since nearly all released pages are benign when phishing is rare even if too many phishing pages are missed. The frozen filters kept their miss rates on unseen Putra pages but not on PhreshPhish, where they have to be refitted.

\subsection{Inference efficiency and deployment requirements}
\label{sec:disc-deploy}

When phishing is rare, the second stage only has to process a small share of the pages. How much time this saves depends on the runtime of the first stage as well as on the share it escalates, so Stage~1 should not be chosen by accuracy alone, as the D3 models show, whose S3 requests take far longer than S1. Because we measured on T4, L4, A100 and L40S GPUs, runtimes can only be compared on the same GPU type, and the cascade estimates hold for the stated combinations of devices.

The smaller SVLMs offer an option when each model must fit within 16\,GB. With the best filter, \texttt{gemma4:12b} reaches the same development F1-Score as the frontier model on all pages at the observed Putra prevalence (0.966) and a higher one at a projected 1\% prevalence (0.314 against 0.259), but behind the direct filter it reaches only 0.182, so this option depends on the trained indicator classifier. Since the two stages were run separately and the SVLMs were timed on an L40S, running both stages together on one 16\,GB GPU, with model loading, scheduling and shared memory, remains to be tested.

Where an A100-class GPU is available, \texttt{d3:27b} is best used behind a smaller filter. At a projected 1\% prevalence, the smallest-filter cascade uses 0.24 T4 hours and 0.06 A100 hours per 1{,}000 pages, compared with 0.29 A100 hours for \texttt{d3:27b} on all pages. The reported break-even A100-to-T4 hourly price ratios are 1.1 for the smallest filter and 3.2 for the best filter. The actual cost depends on hardware prices and utilisation. All runtime estimates cover inference only. Fetching, rendering and preprocessing the pages come on top in operation.

\subsection{Second-stage models and input modalities}
\label{sec:disc-screenshot}

The second-stage comparison reveals a trade-off between F1-Score and recall. In the frozen Putra evaluation, text-only \texttt{d3:27b} has the highest F1-Score, while the evaluated SVLMs detect additional phishing pages. Which second stage is better depends on whether false alarms or missed attacks weigh more. The models differ in architecture and input modality, so the observed recall difference cannot be attributed to screenshots alone. A direct test would hold the model and prompt fixed and compare text-only and screenshot-assisted inference on the same escalated pages. PhreshPhish has no screenshots, so we could compare the two kinds of input only on Putra.

\subsection{Monitoring and adaptation under distribution shift}
\label{sec:disc-shift}

The Putra holdout and PhreshPhish test two different things: whether the filters generalise within a dataset, and whether they transfer to another one. Frozen thresholds retain similar performance on unseen Putra pages but release 19\% to 56\% of the phishing pages on PhreshPhish despite a 1\% development target. The datasets differ in collection period, construction and page characteristics, so we can show that the filters are sensitive to this shift but not which difference causes it. Refitting also distinguishes the two kinds of score: with cut-offs refitted on PhreshPhish, the verdict of the smaller models stays at 0.72 to 0.81, whereas classifiers retrained on the same indicator answers reach 0.92 to 0.95. The indicator questions are therefore the part of the method that carries over to newer phishing, and only the classifier that turns their answers into a score has to be refitted.

A test on the score distribution can signal when a filter needs to be checked. It detected the shift to PhreshPhish reliably in windows of 100--500 pages. Such an alarm does not say what has changed or how many errors the filter now makes. Labels are still needed to find out whether the miss target is exceeded and to refit the filter. We also did not evaluate continuous monitoring, with its repeated tests, detection delay and cumulative false alarms.

Adaptation with 500--1{,}000 balanced labelled pages reduces observed misses while retaining the decision model. Such samples contain 250--500 phishing pages, which are hard to collect when phishing is rare. An operator needs a reliable source of recent labelled phishing pages and a way to check that the labelled sample resembles the incoming traffic. Retraining the downstream classifier works better than adjusting the threshold alone, but the adapted filter still releases fewer pages than it did on Putra.

\subsection{Threats to validity}
\label{sec:disc-limitations}

\paragraph{Fitting and selection}
Phase~A selects classification cut-offs and triage bands on the pages used to assess them. Out-of-fold predictions prevent a classifier from being tested on its own training pages, but the classifier and the threshold are still chosen on the same data. Phase~B cross-validates release thresholds while configuration selection still uses the development results. The frozen Putra evaluation provides a separate assessment of the selected configurations. For adaptation, a guaranteed miss rate on new pages would also require separate data for fitting and calibration and a threshold search that is accounted for statistically.

\paragraph{Metrics and sampling uncertainty}
F1-Score summarises precision and recall but ignores that a missed phishing page and a false alarm have different costs. The prevalence projections keep the error rate of each class fixed. They describe what happens when only the class balance changes, not what happens when the websites themselves change. Approximately 1{,}300 benign development examples per dataset provide limited evidence for the very low false-positive rates needed at 1\% prevalence. The Putra holdout adds 6{,}154 Stage~1 evaluations, while full cascades use a 3{,}460-page subset containing 346 phishing pages. These sample sizes limit how precise our confidence intervals and paired comparisons can be. The bootstrap intervals on the development pages keep the selected cut-off fixed and therefore do not include the uncertainty of selecting it.

\paragraph{Dataset and representation coverage}
Both datasets contain stored research samples. Putra may overlap with model pretraining data, and the page-level split does not establish independence across domains, campaigns or collection periods. The text summary may omit visual or dynamic evidence needed to recognise some attacks. Brand-related indicators also depend on model knowledge of the claimed brand and its domain. PhreshPhish supplies no screenshots, and sensitivity to adversarial page content and alternative question wording remains untested. The generative baselines retain the original prompt from Goldenits et al.~\cite{goldenits2026svlm}, so other prompts could change the relative performance of the stages.

\paragraph{Measurement and reproducibility}
Each model--strategy combination is evaluated once per page, so we cannot report variation between repeated runs. The runtime decomposition assumes that a character of instructions costs as much as a character of page text, which we did not test. Reproduction requires the recorded weights, serving configurations and pinned API version. The behaviour of a hosted service may change later, and the availability and licences of the models limit how they can be deployed. Our results hold for the recorded configurations and may differ for other implementations of these models.

\section{Conclusion}
\label{sec:conclusion}

Typed decision models can reduce the inference workload of phishing website detection by releasing low-scoring pages and escalating the remainder to a second model. Asking the model indicator questions and using its answers as features for a small classifier improves detection more than changing the format of the verdict question. On Putra, the selected release-only cascades detect phishing better than their second stages applied to every page and cut the estimated inference time six- to sevenfold at a projected 1\% phishing share, and frozen filters perform similarly on unseen Putra pages, with miss rates close to their targets.

Transfer is the main limitation. Thresholds fitted on Putra for a 1\% miss target release 19\% to 56\% of the phishing pages on PhreshPhish. The indicator answers remain informative there, however: classifiers retrained on PhreshPhish reach F1-Scores of 0.92 to 0.95, whereas the verdict does not recover. With 500 to 1{,}000 balanced labelled pages, retraining brings the misses back to the target, although the adapted filter escalates far more pages than on Putra. A test on the score distribution detects the shift without labels in fixed offline windows, while continuous monitoring remains to be evaluated.

The next step is to evaluate the complete pipeline on temporally separated traffic, with larger benign samples, separate calibration data, and measurements of monitoring delay and false-alarm rates. Comparing the same model with and without screenshots, testing adversarial pages and varying the wording of the questions would show where the remaining limits lie. Decision models are an efficient filter, but their thresholds have to be validated and maintained on the traffic they serve.

\section*{Data and code availability}
The code used to replicate the results can be found in the GitHub repository \url{https://github.com/sbaresearch/decisionModelPhishing} alongside links to the original dataset sources.

\section*{Declaration of generative AI and AI-assisted technologies in the manuscript preparation process}

During the preparation of this work, the authors used Claude Opus 5.5 and OpenAI Codex to assist with language revision, manuscript structure, and consistency checks. After using these tools, the authors reviewed and edited the content as needed and take full responsibility for the content of the published article.
\printglossaries
\bibliographystyle{elsarticle-num}
\bibliography{bibliography}

\clearpage
\appendix

\section{Question texts}
\label{app:questions}
 
All questions use the canonical wording below. Field names refer to the JSON report (\ref{app:preprocessing}).
 
\subsection*{S1: single Noul (\texttt{is\_\allowbreak{}phishing})}
 
\paragraph{Question} Judging only from the evidence in the state, is this a phishing page: does it use deception, such as impersonating an organisation, service or person, or technical tricks, to get the visitor to take an action that harms them, such as handing over credentials, payment or personal data, or downloading or running malicious software, either directly or through a later step it leads to?
 
\paragraph{Criterion for yes} The page presents itself as, or on behalf of, an organisation, service or person it does not belong to, or uses technical tricks to hide its real origin or purpose, and it asks the visitor to hand over credentials, payment or personal data, or to download, install or run something, or is a step in a flow that leads there. This includes malicious content placed on an otherwise legitimate site. Requests made through text prompts count even when no form is listed, because forms are often built by scripts. A professional look or links to the impersonated organisation's real site do not make the page legitimate.
 
\paragraph{Criterion for no} The page's identity, titles, form targets, downloads and any data it requests are consistent with the organisation that controls the domain it is hosted on, or the page does not claim to be another organisation and neither collects sensitive data nor asks the visitor to download or run anything suspicious. Ordinary logins, shops, blogs, download sites and company pages on their own domains belong here.
 
\subsection*{S2: Choice with option criteria (\texttt{page\_\allowbreak{}verdict})}

\paragraph{Question} Judging only from the evidence in the state, which of the options describes this page? A phishing page uses deception, such as impersonating an organisation, service or person, or technical tricks, to get the visitor to take an action that harms them, such as handing over credentials, payment or personal data, or downloading or running malicious software, either directly or through a later step it leads to.

\paragraph{Option \emph{phishing}} Identical to the S1 criterion for yes.

\paragraph{Option \emph{legitimate}} Identical to the S1 criterion for no.

\paragraph{Option \emph{insufficient evidence}} The state contains too little to judge the page: \texttt{visible\_\allowbreak{}text} is empty or shows only an error, loading, parking or placeholder message, no forms or sign-in prompts are listed, and neither \texttt{page\_\allowbreak{}url} nor the hosts indicate which organisation the page belongs to. Choose this only when neither other option can be judged. A page with little content that still asks for credentials, payment or personal data, prompts a download, or presents itself as an organisation it does not belong to is phishing, not insufficient evidence.
 
\subsection*{S3: indicator Nouls}
 
Asked together with the S1 question in one request. All are yes/no questions.
 
\begin{description}
  \item[\texttt{brand\_\allowbreak{}domain\_\allowbreak{}mismatch}] Judging only from the state, does the page present itself as a well-known brand or organisation, in \texttt{meta.title}, \texttt{meta.meta} or as the site's own name in \texttt{visible\_\allowbreak{}text}, whose official domain is not the registrable domain of \texttt{hosts.page\_\allowbreak{}host}?
  \item[\texttt{links\_\allowbreak{}to\_\allowbreak{}claimed\_\allowbreak{}brand}] Judging only from the state, do many entries in \texttt{hosts.external\_\allowbreak{}hosts} belong to the official domain of the brand the page presents itself as, while \texttt{hosts.page\_\allowbreak{}host} is not that domain? Ignore content-delivery, analytics, font and advertising hosts.
  \item[\texttt{urgency}] Judging only from the state, does \texttt{visible\_\allowbreak{}text} pressure the reader with urgency, threats, account suspension or a time limit?
  \item[\texttt{reward\_\allowbreak{}bait}] Judging only from the state, does \texttt{visible\_\allowbreak{}text} promise a prize, refund, gift or exclusive offer in exchange for entering data or taking an action?
  \item[\texttt{requests\_\allowbreak{}sensitive\_\allowbreak{}data}] Judging only from the state, does the page ask for a password, card or bank data, codes, recovery phrases or personal details, either through inputs in forms or through sign-in or entry prompts in \texttt{visible\_\allowbreak{}text} (forms are often built by scripts and may be missing)?
  \item[\texttt{shell\_\allowbreak{}page}] Judging only from the state, is the page essentially a single login, verification or data-entry step with very little other content in \texttt{visible\_\allowbreak{}text}?
  \item[\texttt{form\_\allowbreak{}offsite}] Judging only from the state, does any form submit to a host whose registrable domain is not that of \texttt{hosts.page\_\allowbreak{}host}, or to an email address or a bare script rather than a page on the same site?
  \item[\texttt{brand\_\allowbreak{}in\_\allowbreak{}url\_\allowbreak{}not\_\allowbreak{}domain}] Judging only from the state, does \texttt{page\_\allowbreak{}url} contain a well-known brand name, or a misspelling of one, in its subdomain, domain or path, while the registrable domain of \texttt{hosts.page\_\allowbreak{}host} is not that brand's official domain?
  \item[\texttt{suspicious\_\allowbreak{}url\_\allowbreak{}shape}] Judging only from the state, does \texttt{page\_\allowbreak{}url} have an unusual shape for a legitimate site: many hyphens, many subdomains, random-looking strings, a very long or deep path, or encoded characters?
  \item[\texttt{ip\_\allowbreak{}or\_\allowbreak{}thirdparty\_\allowbreak{}host}] Judging only from the state, is \texttt{hosts.page\_\allowbreak{}host} an IP address, or a third-party hosting, site-building, cloud-storage or URL-shortening service rather than a domain of the organisation's own?
  \item[\texttt{obfuscated\_\allowbreak{}scripts}] Judging only from the state, do the script summaries show signs of obfuscation, such as very high character entropy, very long scripts, or use of eval, atob or similar decoding functions?
  \item[\texttt{download\_\allowbreak{}prompt}] Judging only from the state, does the page prompt the visitor to download, open or install a file, browser extension, plugin or software update, or to copy and run a command?
\end{description}

\clearpage
\section{Additional results}
\label{app:results}

\subsection*{Decision-model and questioning-strategy comparisons}

The full strategy and S1 comparisons complement \Cref{tab:results-model-summary}. Co-asking indicators changes few verdict labels, consistent with TypedBench's findings for Jev~\cite{sharma2026typedbench}. This differs from the gains reported for related questions in theory-of-mind tasks~\cite{jevtom2026}.

\begin{table}[!tbp]
\centering
\small
\caption{F1-Score per strategy at the cut-off that maximises F1-Score. S3 verdict: the co-asked verdict question, without training. S3 CatBoost: the best of the seven \Gls{ML} classifiers for all models except \texttt{d3:27b} (where XGBoost reaches 0.975), trained on the twelve indicator probabilities and evaluated out of fold (all \Gls{ML} classifiers in \ref{app:combiners}). Jev, the proprietary reference, is not part of the ranking. Bold: best value per column.}
\label{tab:res-strategies}
\begin{tabular}{@{}lcccc@{}}
\toprule
 & \multicolumn{3}{c}{Verdict question} & S3 \Gls{ML} classifier \\
\cmidrule(lr){2-4}\cmidrule(lr){5-5}
Model & S1 & S2 & S3 verdict & CatBoost \\
\midrule
\texttt{d3:27b}        & \textbf{0.969} & \textbf{0.968} & \textbf{0.970} & \textbf{0.972} \\
\texttt{d3:4b}         & 0.928 & 0.919 & 0.928 & 0.953 \\
\texttt{clef-flash:9b} & 0.912 & 0.901 & 0.914 & 0.963 \\
\texttt{kev:9b-q8\_0}  & 0.910 & 0.916 & 0.912 & 0.947 \\
\texttt{nimble-v3:9b}  & 0.889 & 0.890 & 0.889 & 0.948 \\
\texttt{tev1:4b}       & 0.862 & 0.862 & 0.862 & 0.936 \\
\texttt{d1:3b}         & 0.800 & 0.800 & 0.800 & 0.916 \\
\midrule
\texttt{jev-1.14.0} (API)  & 0.953 & 0.951 & 0.950 & 0.961 \\
\bottomrule
\end{tabular}
\end{table}

\begin{table}[!tbp]
\centering
\small
\caption{Stage~1 with S1 (single Noul) on Putra. F1-Score and MCC at the cut-off that maximises F1-Score, F1-Score@0.5 at the default cut-off. Runtime per page with the warm-up page excluded, on a T4 GPU except for \texttt{d3:27b} (A100), whose runtime is not comparable and not marked. The proprietary reference Jev runs on the provider's infrastructure via API and is not part of the ranking. Brackets: 95\% bootstrap intervals. Bold: best value per column among the open models.}
\label{tab:res-s1}
\footnotesize
\setlength{\tabcolsep}{3pt}
\begin{tabular}{@{}lccccccc@{}}
\toprule
Model & F1-Score & F1-Score@0.5 & Cut-off & MCC & Brier & ECE & Time (s) \\
\midrule
\texttt{d3:27b}        & \textbf{0.969} {\scriptsize[.962, .976]} & \textbf{0.968} & 0.514 & \textbf{0.939} & \textbf{0.026} & \textbf{0.011} & 1.03 \\
\texttt{d3:4b}         & 0.928 {\scriptsize[.917, .937]} & 0.925 & 0.408 & 0.854 & 0.061 & 0.033 & 0.87 \\
\texttt{clef-flash:9b} & 0.912 {\scriptsize[.901, .923]} & 0.886 & 0.632 & 0.824 & 0.108 & 0.180 & 1.57 \\
\texttt{kev:9b-q8\_0}  & 0.910 {\scriptsize[.899, .920]} & 0.890 & 0.423 & 0.820 & 0.095 & 0.142 & 1.75 \\
\texttt{nimble-v3:9b}  & 0.889 {\scriptsize[.876, .901]} & 0.569 & 0.042 & 0.776 & 0.225 & 0.272 & 1.64 \\
\texttt{tev1:4b}       & 0.862 {\scriptsize[.846, .875]} & 0.849 & 0.563 & 0.719 & 0.116 & 0.073 & 0.93 \\
\texttt{d1:3b}         & 0.800 {\scriptsize[.784, .815]} & 0.648 & 0.257 & 0.573 & 0.180 & 0.144 & \textbf{0.47} \\
\midrule
\multicolumn{8}{@{}l}{\emph{Proprietary reference (API)}} \\
\texttt{jev-1.14.0} & 0.953 {\scriptsize[.944, .961]} & 0.944 & 0.561 & 0.906 & 0.053 & 0.085 & 0.11 \\
\bottomrule
\end{tabular}
\end{table}

\begin{figure}[!tbp]
  \centering
  \includegraphics[width=\linewidth]{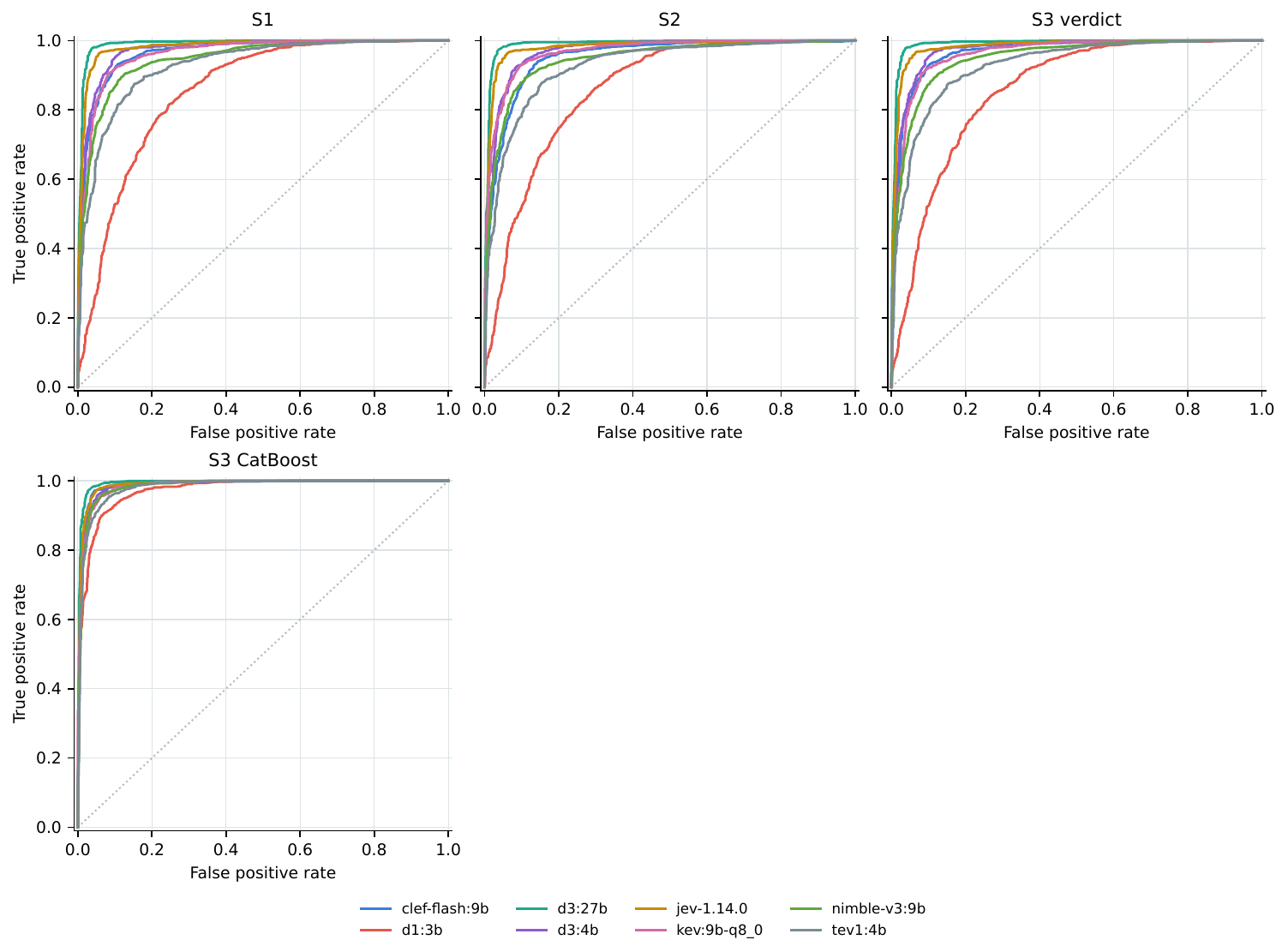}
  \caption{ROC curves of all models, one panel per strategy.}
  \label{fig:res-roc}
\end{figure}

\subsection*{Indicator importance and calibration}

On Putra, brand--domain mismatch, a page that consists of little more than a login or data-entry step and requests for sensitive data have the highest permutation importance, although their ordering differs between models. Urgency, rewards, downloads and obfuscated scripts contribute less. These patterns are consistent with Putra's emphasis on credential theft through brand impersonation~\cite{putra2023dataset}. Permutation importance measures the fitted classifier's reliance on an input and does not establish how accurately the decision model answers the corresponding question.

The reliability diagrams show substantial differences between models. Jev overstates phishing probabilities for uncertain pages, \texttt{clef-flash:9b} overstates them for many legitimate pages, and \texttt{nimble-v3:9b} assigns low probabilities to many phishing pages. Approximately two thirds of pages scored below 0.1 by \texttt{nimble-v3:9b} are phishing. The D3 models are closer to the calibration diagonal. These observations explain the large differences between default and selected cut-off performance in \Cref{tab:res-s1}.

\begin{figure}[!tbp]
  \centering
  \includegraphics[width=\linewidth]{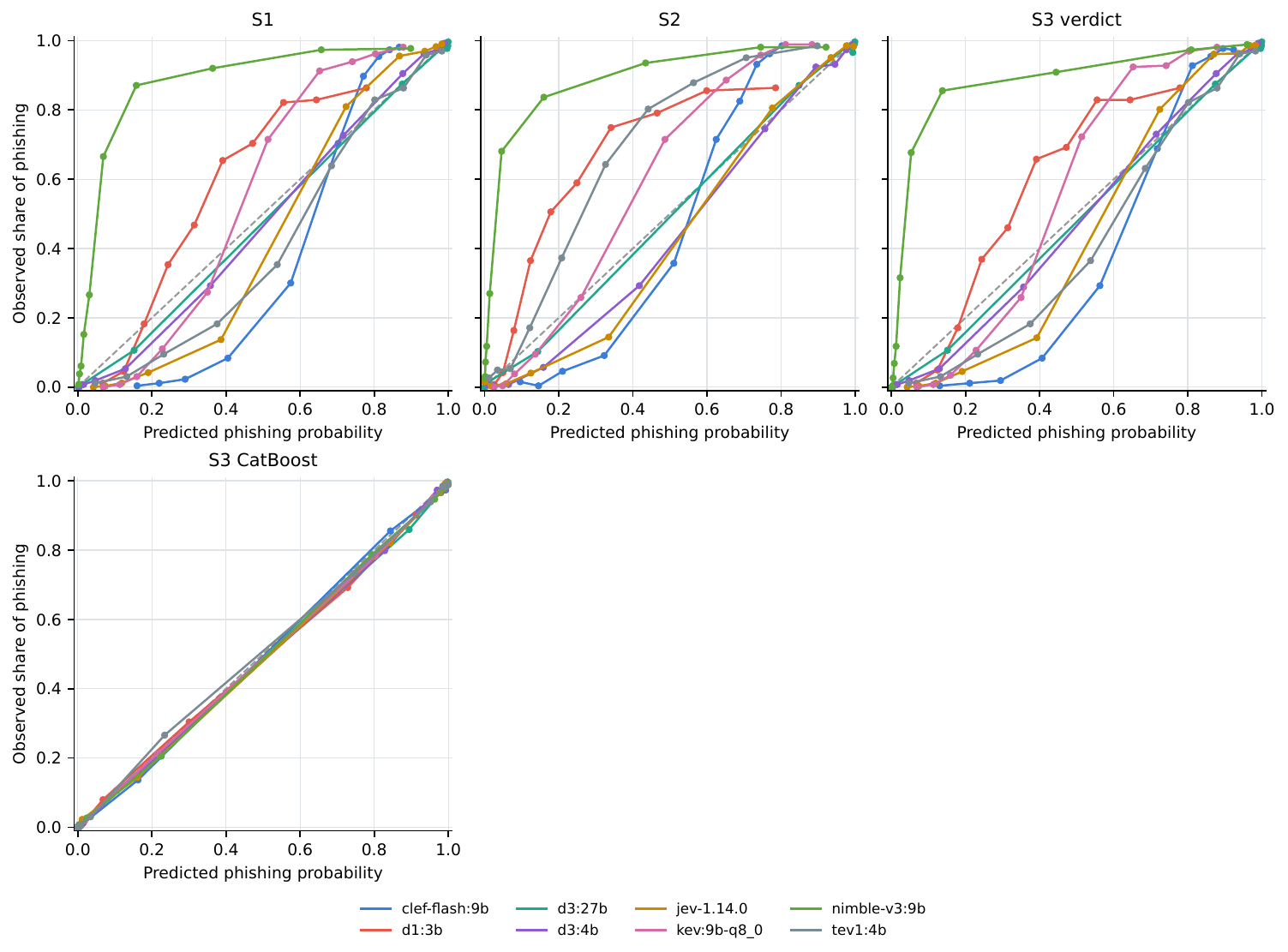}
  \caption{Reliability diagrams (ten equal-count bins). Points below the diagonal mean that the model overstates the phishing probability, points above that it understates it.}
  \label{fig:res-calibration}
\end{figure}

\subsection*{Two-sided triage on Putra}

\begin{table}[!htbp]
\centering
\footnotesize
\setlength{\tabcolsep}{3pt}
\caption{Share of pages (\%) Stage~1 resolves while its kept labels reach 95\% or 99\% accuracy (cut-off maximising F1-Score). Bold: best value per column.}
\label{tab:res-triage}
\begin{tabular}{@{}lcccccccc@{}}
\toprule
 & \multicolumn{2}{c}{S1} & \multicolumn{2}{c}{S2} & \multicolumn{2}{c}{S3 verdict} & \multicolumn{2}{c}{S3 CatBoost} \\
\cmidrule(lr){2-3}\cmidrule(lr){4-5}\cmidrule(lr){6-7}\cmidrule(lr){8-9}
Model & 95\% & 99\% & 95\% & 99\% & 95\% & 99\% & 95\% & 99\% \\
\midrule
\texttt{d3:27b}        & \textbf{100.0} & \textbf{87.7} & \textbf{100.0} & \textbf{84.0} & \textbf{100.0} & \textbf{85.8} & \textbf{100.0} & \textbf{92.4} \\
\texttt{d3:4b}         & 92.7 & 51.8 & 89.4 & 50.2 & 92.7 & 51.6 & \textbf{100.0} & 79.3 \\
\texttt{clef-flash:9b} & 86.9 & 34.7 & 77.8 & 25.2 & 88.0 & 31.8 & \textbf{100.0} & 80.5 \\
\texttt{kev:9b-q8\_0}  & 84.9 & 39.6 & 86.4 & 51.5 & 84.5 & 41.1 & 98.9  & 76.1 \\
\texttt{nimble-v3:9b}  & 69.3 & 21.9 & 70.4 &  6.2 & 73.8 & 27.8 & 99.2  & 72.5 \\
\texttt{tev1:4b}       & 58.6 & 15.8 & 59.3 & 16.1 & 58.7 & 16.0 & 96.2  & 71.3 \\
\texttt{d1:3b}         & 28.0 & 12.5 & 31.9 & 12.8 & 28.1 & 12.9 & 90.8  & 61.0 \\
\midrule
\texttt{jev-1.14.0} (API)  & 100.0 & 56.6 & 100.0 & 44.7 & 100.0 & 54.6 & 100.0 & 80.3 \\
\bottomrule
\end{tabular}
\end{table}

For example, \texttt{d3:4b} with S1 resolves 92.7\% of pages at a 95\% kept-label accuracy target and escalates the remaining 7.3\%, around 190 pages. At a 99\% target, the smaller models' verdict strategies resolve at most half the pages, compared with 61\% to 81\% for their CatBoost classifiers and 92\% for \texttt{d3:27b} with CatBoost. Jev with S1 resolves all pages at 95\% and 57\% at 99\%. Escalated subsets contain 43\% to 68\% phishing. Their class balance alone does not establish that a second stage retains its full-dataset performance on those selected pages.

\begin{figure}[!tbp]
  \centering
  \includegraphics[width=\linewidth]{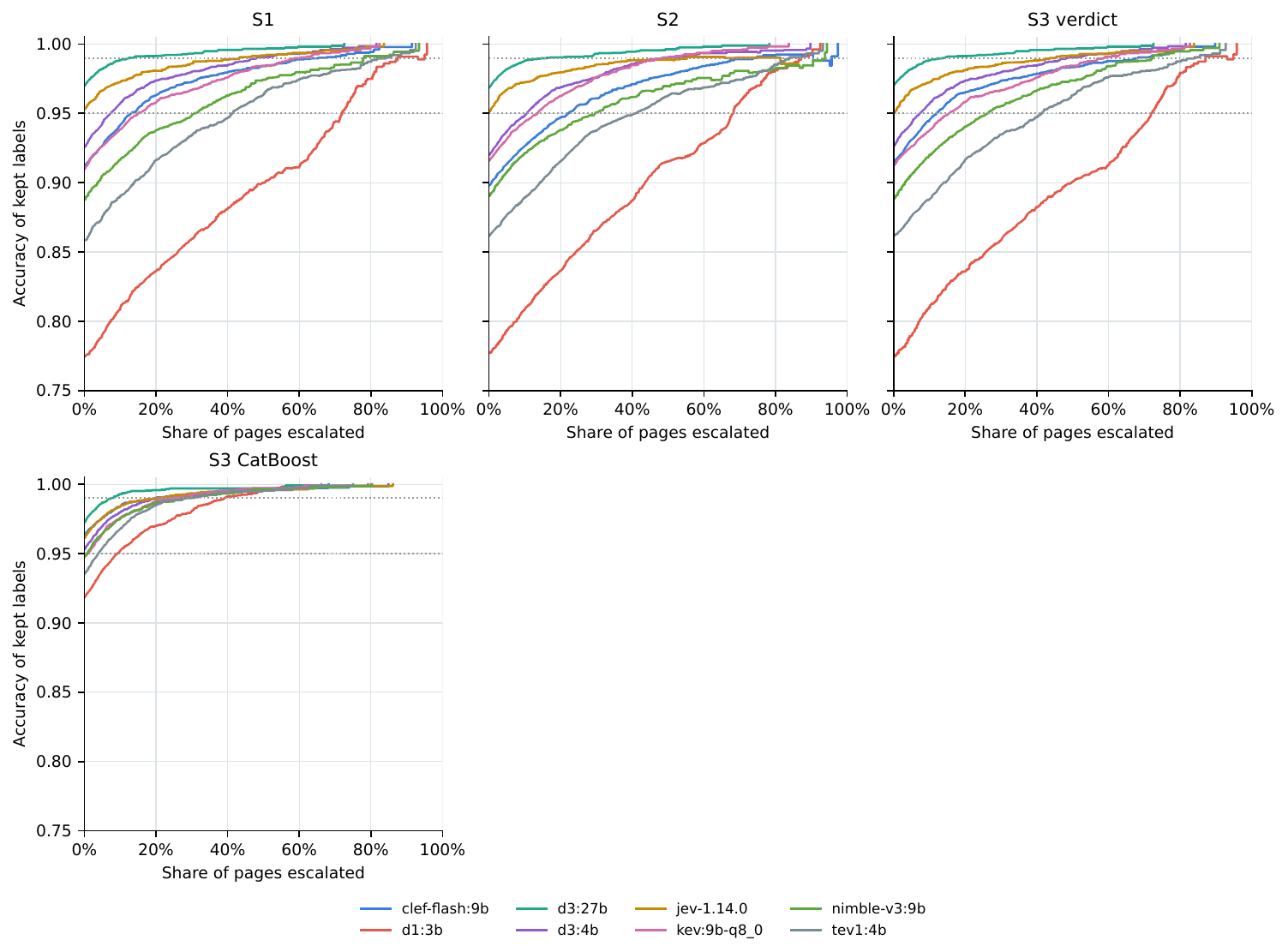}
  \caption{Accuracy of the labels Stage~1 keeps against the share of pages escalated, for the best band at each share. Dotted lines mark the 95\% and 99\% targets.}
  \label{fig:res-frontier}
\end{figure}

\subsection*{Prevalence sensitivity and release-only operating points}

Applying the 95\% kept-accuracy bands unchanged at 1\% prevalence raises the precision of retained phishing labels to at most 0.25. Most configurations escalate up to 13\% of pages, while \texttt{d1:3b} with S1 escalates 53.8\%. Phishing accounts for only 0.6\% to 2.5\% of these escalated pages. The projected class-conditional fraction of phishing released remains unchanged as prevalence varies, while phishing forms a smaller share of all released pages.

\begin{table}[!tbp]
\centering
\footnotesize
\setlength{\tabcolsep}{2pt}
\caption{Precision of phishing labels at lower phishing shares, computed from the per-class rates (\Cref{sec:setup-metrics}). Cut-off only: F1-Score-selected cut-off on Putra, without triage. With triage: band selected for 95\% kept accuracy on Putra and applied unchanged, with the precision of the phishing labels Stage~1 keeps and the share of pages escalated at 1\% phishing. The recall of the cut-off does not depend on the phishing share. For \texttt{d3:27b}, and for \texttt{d3:4b} and \texttt{clef-flash:9b} with CatBoost, the band is empty because the cut-off alone reaches 95\%. Bold: best value per column. Last row: the proprietary reference Jev, queried via API.}
\label{tab:res-prevalence}
\begin{tabular}{@{}llccccccc@{}}
\toprule
 & & \multicolumn{4}{c}{Cut-off only} & \multicolumn{3}{c}{With triage} \\
\cmidrule(lr){3-6}\cmidrule(lr){7-9}
 & & & \multicolumn{3}{c}{Precision at share} & \multicolumn{2}{c}{Precision at share} & Escalated \\
\cmidrule(lr){4-6}\cmidrule(lr){7-8}
Model & Strategy & Recall & 49.3\% & 10\% & 1\% & 10\% & 1\% & at 1\% (\%) \\
\midrule
\texttt{d3:27b}        & S1            & \textbf{0.978} & 0.961 & 0.736 & 0.202 & 0.736 & 0.202 & \textbf{0.0} \\
\texttt{d3:27b}        & S3 CatBoost   & 0.975 & \textbf{0.969} & \textbf{0.783} & \textbf{0.247} & \textbf{0.783} & \textbf{0.247} & \textbf{0.0} \\
\texttt{d3:4b}         & S1            & 0.966 & 0.892 & 0.485 & 0.079 & 0.605 & 0.122 & 6.3 \\
\texttt{d3:4b}         & S2            & 0.925 & 0.913 & 0.546 & 0.099 & 0.641 & 0.140 & 9.3 \\
\texttt{clef-flash:9b} & S1            & 0.931 & 0.894 & 0.491 & 0.081 & 0.623 & 0.131 & 12.9 \\
\texttt{kev:9b-q8\_0}  & S2            & 0.929 & 0.903 & 0.514 & 0.088 & 0.696 & 0.172 & 10.9 \\
\texttt{d1:3b}         & S1            & 0.912 & 0.712 & 0.220 & 0.025 & 0.557 & 0.102 & 53.8 \\
\texttt{d3:4b}         & S3 CatBoost   & 0.964 & 0.942 & 0.650 & 0.144 & 0.650 & 0.144 & \textbf{0.0} \\
\texttt{clef-flash:9b} & S3 CatBoost   & 0.971 & 0.955 & 0.706 & 0.179 & 0.706 & 0.179 & \textbf{0.0} \\
\texttt{kev:9b-q8\_0}  & S3 CatBoost   & 0.956 & 0.939 & 0.636 & 0.137 & 0.656 & 0.148 & 0.6 \\
\texttt{d1:3b}         & S3 CatBoost   & 0.907 & 0.926 & 0.588 & 0.115 & 0.631 & 0.134 & 10.2 \\
\midrule
\texttt{jev-1.14.0} & S1 & 0.962 & 0.943 & 0.655 & 0.147 & 0.655 & 0.147 & 0.0 \\
\bottomrule
\end{tabular}
\end{table}

\begin{table}[!tbp]
\centering
\footnotesize
\setlength{\tabcolsep}{2.5pt}
\caption{Release-only triage: share of all pages sent to Stage~2 and phishing share among them (both in \%), for miss targets of 1\% and 2\%, at phishing shares of 10\% and 1\%. Last column: share of phishing pages (\%) Stage~1 must release for the sent pages to contain 20\% phishing at a phishing share of 1\%. Bold: best value per column (fewest pages sent, highest phishing share, least phishing released). Last row: the proprietary reference Jev, queried via API.}
\label{tab:res-releaseonly}
\begin{tabular}{@{}llccccccccc@{}}
\toprule
 & & \multicolumn{4}{c}{10\% phishing} & \multicolumn{4}{c}{1\% phishing} & 20\% sent \\
\cmidrule(lr){3-6}\cmidrule(lr){7-10}
 & & \multicolumn{2}{c}{$m=1\%$} & \multicolumn{2}{c}{$m=2\%$} & \multicolumn{2}{c}{$m=1\%$} & \multicolumn{2}{c}{$m=2\%$} & at 1\%: \\
\cmidrule(lr){3-4}\cmidrule(lr){5-6}\cmidrule(lr){7-8}\cmidrule(lr){9-10}
Model & Strategy & sent & phish & sent & phish & sent & phish & sent & phish & released \\
\midrule
\texttt{d3:27b}        & S1            & 16.7 & 59.2 & 13.7 & 71.8 & 8.5 & 11.7 & 5.2 & 18.8 & 2.2 \\
\texttt{d3:27b}        & S3 CatBoost   & \textbf{15.6} & \textbf{63.6} & \textbf{13.1} & \textbf{74.8} & \textbf{7.2} & \textbf{13.7} & \textbf{4.6} & \textbf{21.2} & \textbf{1.9} \\
\texttt{d3:4b}         & S1            & 37.0 & 26.8 & 24.5 & 40.0 & 30.8 & 3.2 & 17.2 &  5.7 & 24.6 \\
\texttt{d3:4b}         & S2            & 37.1 & 26.7 & 28.2 & 34.7 & 30.9 & 3.2 & 21.2 &  4.6 & 30.9 \\
\texttt{clef-flash:9b} & S1            & 44.7 & 22.2 & 34.6 & 28.4 & 39.3 & 2.5 & 28.2 &  3.5 & 27.5 \\
\texttt{kev:9b-q8\_0}  & S2            & 45.5 & 21.8 & 36.5 & 26.9 & 40.2 & 2.5 & 30.4 &  3.2 & 25.4 \\
\texttt{d3:4b}         & S3 CatBoost   & 22.3 & 44.5 & 17.9 & 54.8 & 14.6 & 6.8 &  9.9 &  9.9 &  7.6 \\
\texttt{clef-flash:9b} & S3 CatBoost   & 20.7 & 47.9 & 16.8 & 58.5 & 12.9 & 7.7 & 8.6 & 11.4 & 3.9 \\
\texttt{kev:9b-q8\_0}  & S3 CatBoost   & 26.9 & 36.8 & 19.6 & 50.1 & 19.7 & 5.0 & 11.7 &  8.4 &  8.4 \\
\texttt{nimble-v3:9b}  & S3 CatBoost   & 25.0 & 39.7 & 21.1 & 46.5 & 17.5 & 5.6 & 13.4 &  7.3 &  8.7 \\
\texttt{d1:3b}         & S3 CatBoost   & 36.5 & 27.2 & 28.2 & 34.7 & 30.2 & 3.3 & 21.2 &  4.6 & 21.1 \\
\midrule
\texttt{jev-1.14.0} & S1 & 36.4 & 27.3 & 25.1 & 39.1 & 30.1 & 3.3 & 17.8 & 5.5 & 8.2 \\
\bottomrule
\end{tabular}
\end{table}

\begin{figure}[!tbp]
  \centering
  \includegraphics[width=\linewidth]{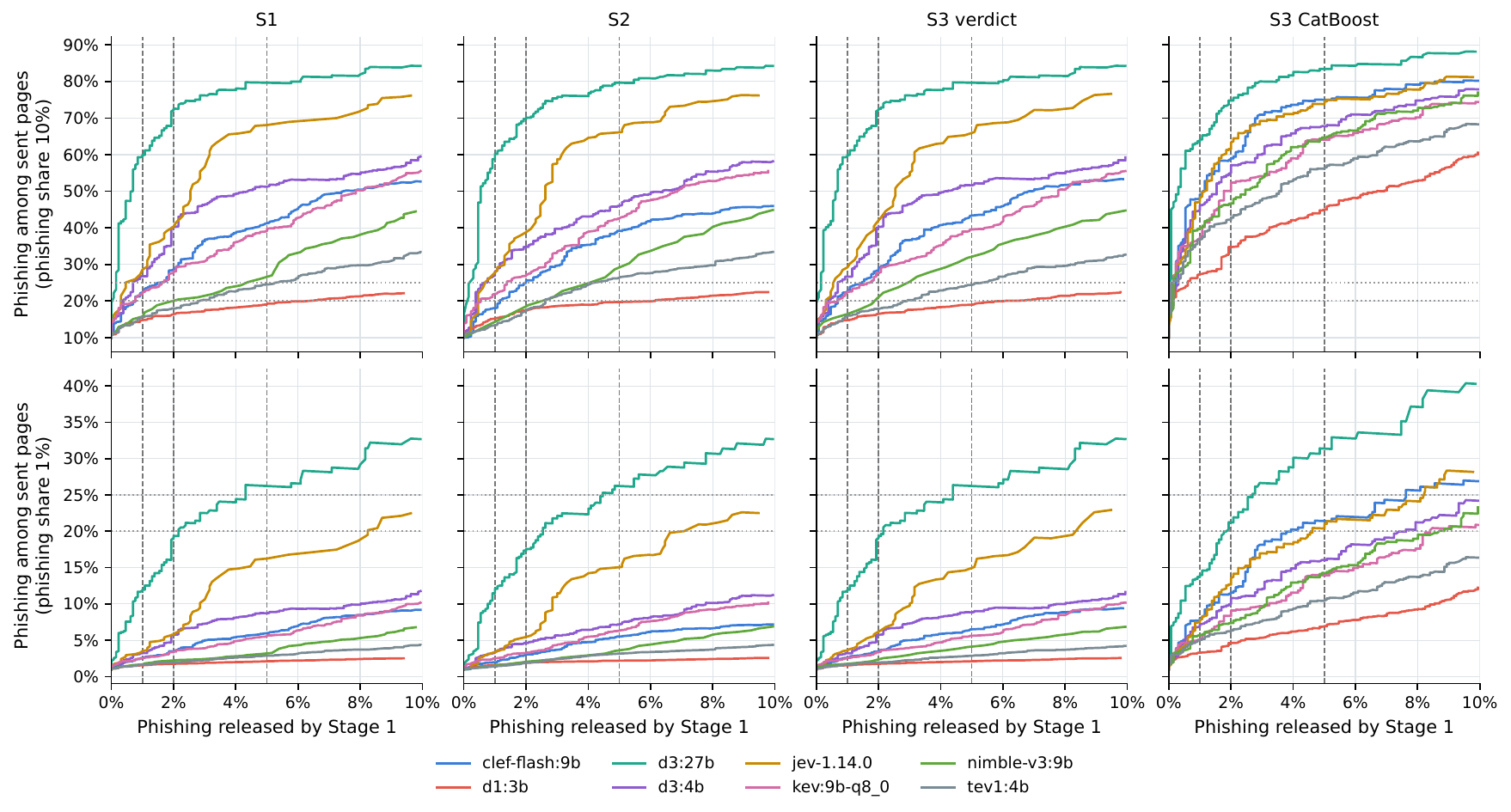}
  \caption{Release-only triage: phishing share among the pages sent to Stage 2 against the share of phishing pages Stage 1 releases, at 10\% (top) and 1\% (bottom) phishing. Dotted horizontal lines mark 20\% and 25\%, dashed vertical lines the miss targets of 1\%, 2\% and 5\%.}
  \label{fig:res-releaseonly}
\end{figure}

\subsection*{Two-sided triage at low prevalence}

\begin{figure}[!htbp]
\centering
\includegraphics[width=\linewidth]{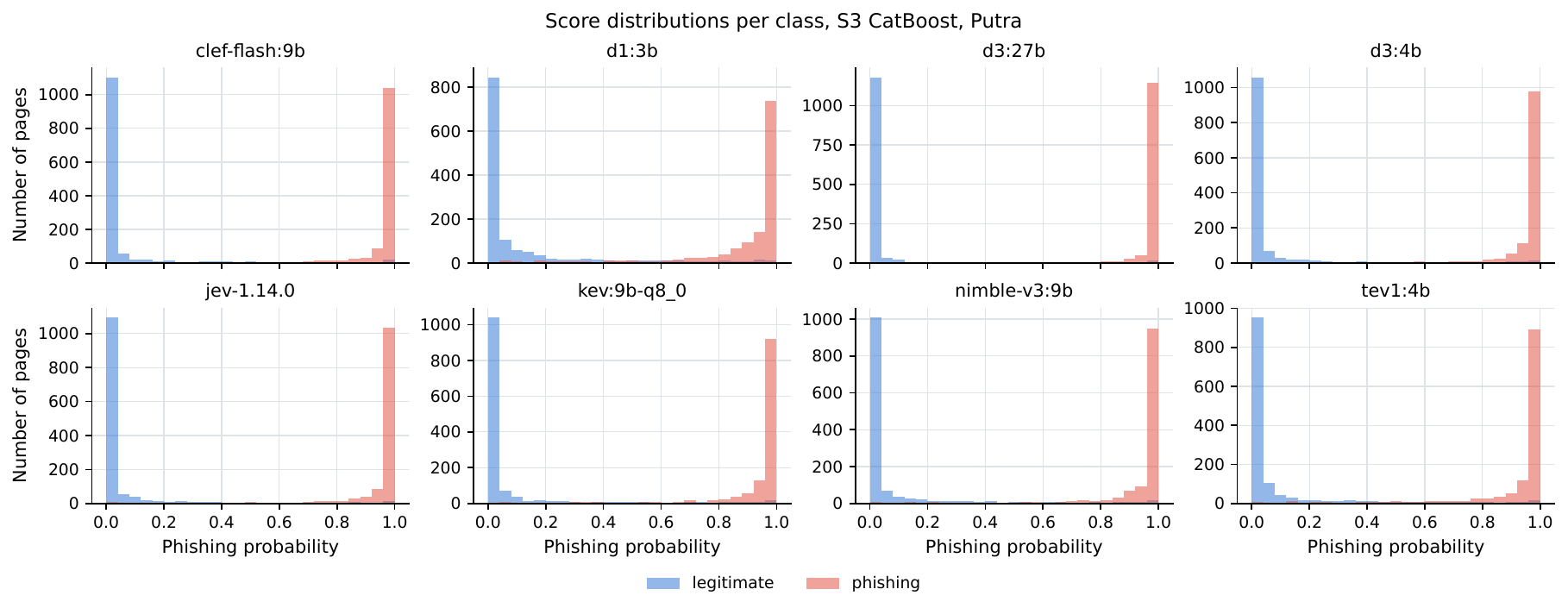}
\caption{Score distributions per class on Putra for S3 with CatBoost, one panel per model. Blue: benign pages, red: phishing pages. \Cref{fig:shift-distributions} shows the S1 distributions.}
\label{fig:res-distributions}
\end{figure}

The score distributions in \Cref{fig:shift-distributions,fig:res-distributions} motivate testing an upper phishing threshold in addition to the release threshold. At 10\% prevalence, CatBoost classifiers for models up to 9b parameters can label an estimated 46\% to 61\% of phishing pages at 90\% precision, and \texttt{d3:27b} with CatBoost reaches 89\%. For \texttt{clef-flash:9b} with CatBoost, this reduces escalation at a 2\% miss target from 17\% to 11\%. The conservative precision bound supports the target on Putra only for \texttt{d3:27b} and \texttt{d1:3b} with CatBoost, which label 65\% and 34\% of phishing pages, respectively. On PhreshPhish, it supports the target for six of the eight models. At 1\% prevalence, the required false-positive rate is 0.1\%, which the available benign samples do not substantiate for any evaluated configuration. The procedure is specified in \ref{app:triage-protocols}.

\clearpage

\subsection*{Score distributions on Putra}

\clearpage

\subsection*{Score distributions on PhreshPhish}
\label{app:distributions}

\begin{figure}[!htbp]
\centering
\includegraphics[width=\linewidth]{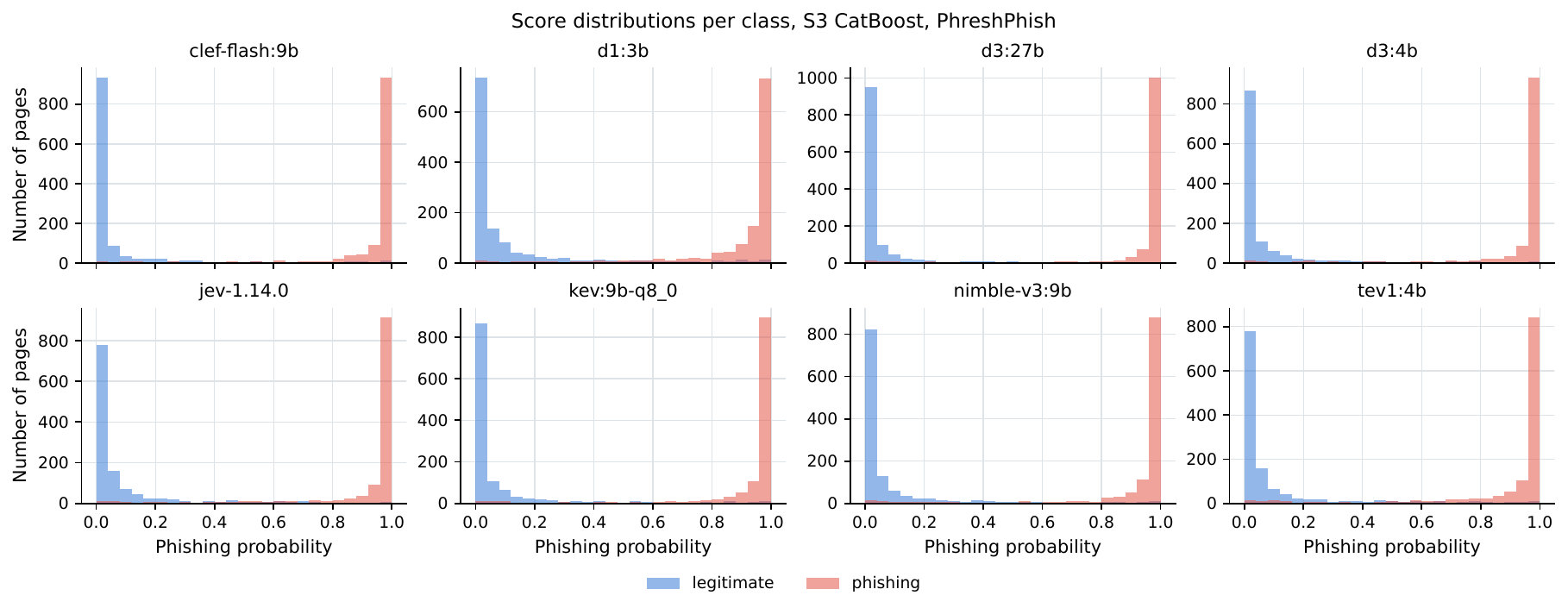}
\caption{Score distributions per class on PhreshPhish for S3 with CatBoost trained within PhreshPhish. \Cref{fig:shift-distributions} shows the S1 distributions.}
\label{fig:app-distributions-phreshphish}
\end{figure}

\subsection*{Within-PhreshPhish strategy and indicator comparisons}
\label{app:phreshphish-details}

With locally selected thresholds, S1 reaches F1-Scores of 0.724--0.806 for models up to 9b parameters, compared with 0.800--0.928 on Putra. The other verdict formats do not consistently recover this loss. \texttt{d3:27b} reaches 0.888 with S1 on PhreshPhish, compared with 0.645 using its unchanged Putra cut-off. At a 95\% kept-label accuracy target, smaller-model S1 configurations decide at most 30\% of pages without escalation, compared with 91--98\% for CatBoost. In the within-PhreshPhish cascade comparison, the direct and Jev filters escalate 93--98\% of pages and provide little runtime saving.

The strategy results below use cut-offs selected on PhreshPhish and classifiers trained and evaluated out of fold within PhreshPhish. Frozen transfer is reported separately in \Cref{tab:res-transfer}. The leading indicator features differ from those on Putra, with hosting and suspicious-URL signals receiving greater importance. The datasets' differing collection periods and construction prevent attributing this change to a single cause. Goldenits et al.~\cite{goldenits2026svlm} also reported poor transfer of their tuned SVLM prompts on these pages.

\begin{table}[!tbp]
\centering
\small
\caption{F1-Score on PhreshPhish per strategy at the F1-Score-selected cut-off, with the S3 \Gls{ML} classifier trained and evaluated out of fold within PhreshPhish, and S1 on Putra for comparison. Bold: best value per column among the open models. \texttt{d3:27b} ran on an A100.}
\label{tab:res-phreshphish}
\begin{tabular}{@{}lccccc@{}}
\toprule
 & \multicolumn{4}{c}{PhreshPhish} & Putra \\
\cmidrule(lr){2-5}\cmidrule(lr){6-6}
Model & S1 & S2 & S3 verdict & S3 CatBoost & S1 \\
\midrule
\texttt{d3:27b}        & \textbf{0.888} & \textbf{0.870} & \textbf{0.887} & \textbf{0.951} & \textbf{0.969} \\
\texttt{d3:4b}         & 0.778 & 0.779 & 0.777 & 0.936 & 0.928 \\
\texttt{clef-flash:9b} & 0.783 & 0.751 & 0.778 & 0.943 & 0.912 \\
\texttt{kev:9b-q8\_0}  & 0.806 & 0.821 & 0.805 & 0.941 & 0.910 \\
\texttt{nimble-v3:9b}  & 0.731 & 0.677 & 0.740 & 0.936 & 0.889 \\
\texttt{tev1:4b}       & 0.777 & 0.701 & 0.776 & 0.927 & 0.862 \\
\texttt{d1:3b}         & 0.724 & 0.735 & 0.725 & 0.922 & 0.800 \\
\midrule
\texttt{jev-1.14.0} (API) & 0.806 & 0.769 & 0.807 & 0.931 & 0.953 \\
\bottomrule
\end{tabular}
\end{table}

\subsection*{Runtime}
\label{app:runtime}

\begin{table}[h]
\centering
\footnotesize
\caption{Runtime per page on Putra, warm-up page excluded: mean, median and 95th percentile in seconds, total time for all pages in minutes, and pages per minute. Decision models on a T4, \texttt{d3:27b} on an A100, Jev via API (not comparable).}
\label{tab:app-runtime}
\begin{tabular}{@{}llrrrrr@{}}
\toprule
Model & Strategy & Mean & Median & 95th pct. & Total (min) & Pages/min \\
\midrule
\texttt{d1:3b}         & S1 & 0.47 & 0.52 & 0.60 & 20.5 & 128.5 \\
                       & S2 & 0.48 & 0.52 & 0.60 & 21.1 & 125.0 \\
                       & S3 & 0.85 & 0.89 & 0.98 & 37.2 & 70.7 \\
\texttt{d3:4b}         & S1 & 0.87 & 0.91 & 1.15 & 38.1 & 69.1 \\
                       & S2 & 0.95 & 1.00 & 1.24 & 41.7 & 63.0 \\
                       & S3 & 9.22 & 10.03 & 12.91 & 404.2 & 6.5 \\
\texttt{tev1:4b}       & S1 & 0.93 & 0.98 & 1.22 & 40.7 & 64.6 \\
                       & S2 & 0.96 & 1.02 & 1.25 & 42.1 & 62.4 \\
                       & S3 & 1.95 & 2.02 & 2.26 & 85.6 & 30.7 \\
\texttt{clef-flash:9b} & S1 & 1.57 & 1.69 & 2.13 & 69.0 & 38.1 \\
                       & S2 & 1.61 & 1.75 & 2.14 & 70.6 & 37.2 \\
                       & S3 & 3.02 & 3.12 & 3.56 & 132.2 & 19.9 \\
\texttt{nimble-v3:9b}  & S1 & 1.64 & 1.72 & 2.12 & 71.8 & 36.7 \\
                       & S2 & 1.68 & 1.76 & 2.14 & 73.4 & 35.8 \\
                       & S3 & 3.15 & 3.26 & 3.68 & 138.1 & 19.0 \\
\texttt{kev:9b-q8\_0}  & S1 & 1.75 & 1.87 & 2.33 & 76.8 & 34.3 \\
                       & S2 & 1.80 & 1.92 & 2.36 & 79.1 & 33.3 \\
                       & S3 & 2.89 & 3.03 & 3.46 & 126.9 & 20.7 \\
\texttt{d3:27b} (A100) & S1 & 1.03 & 1.07 & 1.34 & 45.2 & 58.3 \\
                       & S2 & 1.10 & 1.14 & 1.39 & 48.4 & 54.3 \\
                       & S3 & 13.21 & 14.39 & 18.19 & 579.2 & 4.5 \\
\midrule
\texttt{jev-1.14.0} (API) & S1 & 0.11 & 0.11 & 0.14 & 4.9 & 538.3 \\
                       & S2 & 0.11 & 0.11 & 0.14 & 4.9 & 535.8 \\
                       & S3 & 0.11 & 0.11 & 0.14 & 5.0 & 527.5 \\
\bottomrule
\end{tabular}
\end{table}

Per-page runtime correlates strongly with page-summary length (Pearson $r=0.94$ to $0.96$). Under the assumption that instruction characters cost as much as page characters, the longer S3 instructions account for 43\% to 75\% of the S3 runtime increase for the five open models with modest overhead. Assigning their entire increase to the twelve extra questions gives an upper estimate of 9\% of S1 runtime per additional question. The D3 models have much greater overhead, with S3 taking 10.6 and 12.8 times as long as S1. These timings are consistent with limited computational sharing across questions, but do not identify the serving implementation. The regression and its assumptions are specified in \ref{app:runtime-analysis}.

\begin{figure}[!tbp]
  \centering
  \includegraphics[width=0.75\linewidth]{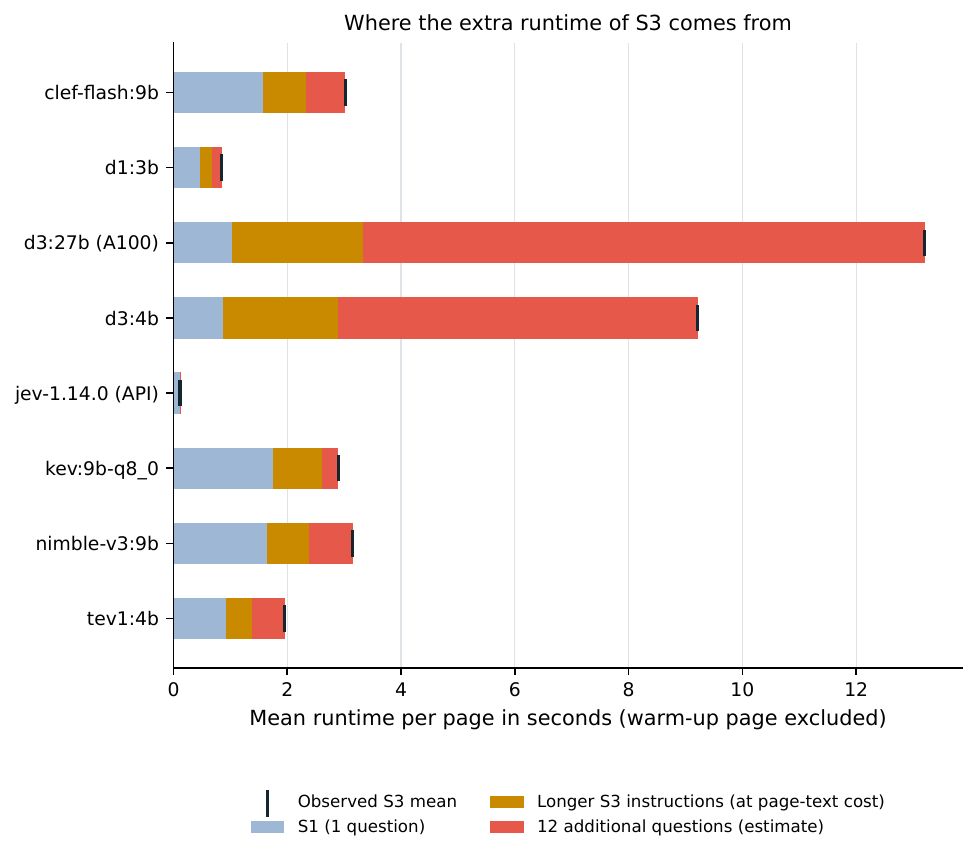}
  \caption{Mean runtime of S3 per page, split into the runtime of S1, the part explained by the longer S3 instructions if instruction characters cost as much as page characters, and the remainder attributed to the twelve additional questions (pooled regression per model, warm-up page excluded). Labels name the hardware where it differs from the T4: d3:27b ran on an A100 and Jev through its API, so their runtimes are not directly comparable.}
  \label{fig:res-runtime-questions}
\end{figure}

\subsection*{S3 \Gls{ML} classifiers}
\label{app:combiners}

S3 indicator probabilities are inputs to seven classifiers with standard settings and no hyperparameter tuning: logistic regression, Gaussian naive Bayes, an RBF support vector machine with sigmoid-calibrated outputs~\cite{cortes1995support,platt1999probabilistic}, random forest~\cite{breiman2001random}, Extra Trees~\cite{geurts2006extremely}, XGBoost~\cite{chen2016xgboost} and CatBoost~\cite{prokhorenkova2018catboost}.

\begin{table}[h]
\centering
\small
\caption{F1-Score of every S3 \Gls{ML} classifier at the cut-off that maximises F1-Score, out of fold. Verdict: the co-asked S3 verdict question without training. Bold: best value per column.}
\label{tab:app-combiners}
\resizebox{\linewidth}{!}{%
\begin{tabular}{@{}lcccccccc@{}}
\toprule
Model & Verdict & Log.\ reg. & Naive Bayes & SVM & Random forest & Extra Trees & XGBoost & CatBoost \\
\midrule
\texttt{d3:27b}        & \textbf{0.970} & \textbf{0.949} & \textbf{0.939} & \textbf{0.951} & \textbf{0.969} & \textbf{0.967} & \textbf{0.975} & \textbf{0.972} \\
\texttt{d3:4b}         & 0.928 & 0.905 & 0.898 & 0.938 & 0.951 & 0.947 & 0.950 & 0.953 \\
\texttt{clef-flash:9b} & 0.914 & 0.928 & 0.920 & 0.942 & 0.953 & 0.950 & 0.956 & 0.963 \\
\texttt{kev:9b-q8\_0}  & 0.912 & 0.916 & 0.909 & 0.939 & 0.938 & 0.942 & 0.945 & 0.947 \\
\texttt{nimble-v3:9b}  & 0.889 & 0.906 & 0.891 & 0.913 & 0.941 & 0.933 & 0.943 & 0.948 \\
\texttt{tev1:4b}       & 0.862 & 0.893 & 0.878 & 0.926 & 0.928 & 0.932 & 0.930 & 0.936 \\
\texttt{d1:3b}         & 0.800 & 0.855 & 0.839 & 0.900 & 0.915 & 0.914 & 0.915 & 0.916 \\
\midrule
\texttt{jev-1.14.0} (API) & 0.950 & 0.923 & 0.910 & 0.943 & 0.960 & 0.955 & 0.960 & 0.961 \\
\bottomrule
\end{tabular}}
\end{table}

\subsection*{S2 triage rules}
\label{app:s2rules}

\begin{table}[h]
\centering
\footnotesize
\setlength{\tabcolsep}{4pt}
\caption{S2 triage rules. (i) Most probable option, escalating \emph{insufficient evidence}. (ii) As (i), also escalating answers with a confidence below 0.25. (iii) Band around the cut-off on the probability of \emph{phishing}, escalating at most as many pages as rule~(i). Missed phishing and false alarms count the kept labels. For the D3 models, the confidence is entropy-based (\ref{app:triage-protocols}). Bold: most accurate rule per model.}
\label{tab:app-s2rules}
\begin{tabular}{@{}llcccc@{}}
\toprule
Model & Rule & Escalated (\%) & Accuracy kept & Missed phishing & False alarms \\
\midrule
\texttt{d3:4b}         & (i)   &  3.4 & 0.913 &  34 & 186 \\
                       & (ii)  & 15.5 & \textbf{0.947} &  10 & 107 \\
                       & (iii) &  3.4 & 0.932 &  71 & 101 \\
\texttt{clef-flash:9b} & (i)   &  4.6 & 0.859 &  23 & 330 \\
                       & (ii)  & 13.5 & 0.890 &  17 & 233 \\
                       & (iii) &  4.6 & \textbf{0.912} &  74 & 146 \\
\texttt{kev:9b-q8\_0}  & (i)   &  2.1 & 0.909 & 129 & 106 \\
                       & (ii)  & 10.6 & \textbf{0.930} &  88 &  76 \\
                       & (iii) &  2.1 & 0.923 &  74 & 124 \\
\texttt{nimble-v3:9b}  & (i)   &  5.2 & 0.764 & 568 &  20 \\
                       & (ii)  &  9.5 & 0.780 & 511 &  14 \\
                       & (iii) &  5.1 & \textbf{0.909} & 123 & 105 \\
\texttt{tev1:4b}       & (i)   & 18.4 & 0.876 & 180 &  87 \\
                       & (ii)  & 32.6 & \textbf{0.917} &  98 &  49 \\
                       & (iii) & 18.4 & 0.912 &  74 & 115 \\
\texttt{d1:3b}         & (i)   &  1.3 & 0.690 & 696 & 110 \\
                       & (ii)  & 10.9 & 0.703 & 615 &  80 \\
                       & (iii) &  1.1 & \textbf{0.780} & 121 & 451 \\
\texttt{d3:27b}        & (i)   &  3.0 & 0.968 &  24 &  57 \\
                       & (ii)  &  4.9 & 0.974 &  18 &  48 \\
                       & (iii) &  2.8 & \textbf{0.977} &  22 &  36 \\
\midrule
\texttt{jev-1.14.0} (API) & (i)   &  2.2 & 0.947 &  35 & 101 \\
                       & (ii)  &  3.1 & 0.951 &  30 &  94 \\
                       & (iii) &  2.1 & \textbf{0.959} &  42 &  64 \\
\bottomrule
\end{tabular}
\end{table}

\subsection*{Complete cascade configurations and results}

The tables retain all evaluated first-stage alternatives, second stages and operating points. For the direct S1 filter, a release threshold is still fitted. The ``bal.'' rule targets at least 20\% phishing among escalated pages at a projected 1\% prevalence and uses a different miss operating point from the 1\% and 2\% rules. Dollar columns report Stage~2 charges or estimates and exclude Stage~1 cost.

\begin{table}[!tbp]
\centering
\small
\caption{Models in the full cascade, selected from the Phase~A results by the criteria of \Cref{sec:method-phaseB}. Stage~1 filters are named after their role. Stage~2 roles: best transfer to PhreshPhish, best with screenshot on Putra, fits into 16\,GB, frontier reference, text only.}
\label{tab:cascade-setup}
\begin{tabular}{@{}lllll@{}}
\toprule
Stage & Name & Model & Strategy & GPU \\
\midrule
1 & best          & \texttt{clef-flash:9b} & S3 with CatBoost & T4 \\
1 & direct & \texttt{d3:4b}         & S1               & T4 \\
1 & smallest      & \texttt{d1:3b}         & S3 with CatBoost & T4 \\
1 & large         & \texttt{d3:27b}        & S1               & A100 \\
1 & proprietary   & \texttt{jev-1.14.0}    & S1               & API \\
\midrule
2 & transfer & \texttt{gemma4:31b}       & \Gls{SVLM} & L40S \\
2 & screenshot & \texttt{muse-glimmer:30b} & \Gls{SVLM} & L40S \\
2 & 16\,GB & \texttt{gemma4:12b}, \texttt{qwen3.5:9b} & \Gls{SVLM} & L40S \\
2 & frontier & \texttt{gpt-5.6-sol} & \Gls{SVLM} & API \\
2 & text only     & \texttt{d3:27b}        & S1               & A100 \\
\bottomrule
\end{tabular}
\end{table}

\begin{table}[!tbp]
\centering
\footnotesize
\setlength{\tabcolsep}{2.5pt}
\caption{Cascades with an \Gls{SVLM} as Stage~2 on Putra: final F1-Score at the observed phishing share, at 10\% and at 1\%, share of pages sent to Stage~2, and runtime and Stage~2 cost per 1{,}000 pages at 1\% phishing. Stage~1 filters: best \texttt{clef-flash:9b} with S3 CatBoost, direct \texttt{d3:4b} with S1, smallest \texttt{d1:3b} with S3 CatBoost, large \texttt{d3:27b} with S1. Runtime: decision models on a T4 (\texttt{d3:27b} on an A100), \Glspl{SVLM} on an L40S, \texttt{gpt-5.6-sol} via API. Cost of Stage~1 not included. Rules: miss target $m$, or at least 20\% phishing among sent pages at 1\% (``bal.''). Bold: best value per column among the cascades.}
\label{tab:res-cascade}
\begin{tabular}{@{}lllcccccc@{}}
\toprule
 & & & \multicolumn{3}{c}{F1-Score} & Sent & Hours & Cost \\
 & & & \multicolumn{3}{c}{at phishing share} & (\%) & & (\$) \\
\cmidrule(lr){4-6}
Stage 1 filter & Rule & Stage 2 & 49.3\% & 10\% & 1\% & at 1\% & at 1\% & at 1\% \\
\midrule
\multicolumn{9}{@{}l}{\emph{SVLM as Stage~2}} \\
Best & $m=1\%$ & \texttt{gemma4:31b} & 0.965 & 0.790 & 0.259 & 12.6 & 2.65 & 1.79 \\
Best & $m=1\%$ & \texttt{muse-glimmer:30b} & 0.969 & 0.828 & 0.312 & 12.6 & 2.22 & 1.37 \\
Best & $m=1\%$ & \texttt{gpt-5.6-sol} & \textbf{0.971} & 0.848 & 0.349 & 12.6 & 1.08 & 2.90 \\
Best & $m=2\%$ & \texttt{gemma4:31b} & 0.969 & 0.843 & 0.343 & 8.3 & 2.03 & 1.18 \\
Best & $m=2\%$ & \texttt{muse-glimmer:30b} & 0.970 & 0.866 & 0.393 & 8.3 & 1.75 & 0.90 \\
Best & $m=2\%$ & \texttt{gpt-5.6-sol} & 0.970 & 0.878 & 0.424 & 8.3 & 0.99 & 1.91 \\
Best & bal. & \texttt{gemma4:31b} & 0.966 & 0.881 & 0.442 & \textbf{4.7} & 1.52 & 0.67 \\
Best & bal. & \texttt{muse-glimmer:30b} & 0.965 & 0.889 & 0.473 & \textbf{4.7} & 1.36 & \textbf{0.52} \\
Best & bal. & \texttt{gpt-5.6-sol} & 0.965 & \textbf{0.900} & \textbf{0.509} & \textbf{4.7} & 0.93 & 1.09 \\
Direct & $m=2\%$ & \texttt{gemma4:31b} & 0.953 & 0.743 & 0.213 & 17.5 & 2.75 & 2.49 \\
Direct & $m=2\%$ & \texttt{muse-glimmer:30b} & 0.960 & 0.796 & 0.272 & 17.5 & 2.16 & 1.90 \\
Direct & $m=2\%$ & \texttt{gpt-5.6-sol} & 0.963 & 0.822 & 0.309 & 17.5 & 0.57 & 4.01 \\
Smallest & $m=2\%$ & \texttt{gemma4:31b} & 0.956 & 0.772 & 0.244 & 22.1 & 3.41 & 3.14 \\
Smallest & $m=2\%$ & \texttt{muse-glimmer:30b} & 0.962 & 0.827 & 0.320 & 22.1 & 2.66 & 2.40 \\
Smallest & $m=2\%$ & \texttt{gpt-5.6-sol} & 0.966 & 0.858 & 0.380 & 22.1 & 0.65 & 5.07 \\
Large & $m=2\%$ & \texttt{gemma4:31b} & 0.967 & 0.818 & 0.298 & 6.0 & 1.15 & 0.86 \\
Large & $m=2\%$ & \texttt{muse-glimmer:30b} & 0.969 & 0.837 & 0.331 & 6.0 & 0.95 & 0.65 \\
Large & $m=2\%$ & \texttt{gpt-5.6-sol} & 0.967 & 0.838 & 0.334 & 6.0 & \textbf{0.40} & 1.38 \\
\midrule
\multicolumn{9}{@{}l}{\emph{References}} \\
\multicolumn{3}{@{}l}{SVLM on all pages: \texttt{gemma4:31b}}       & 0.934 & 0.621 & 0.130 & 100 & 14.33 & 14.19 \\
\multicolumn{3}{@{}l}{SVLM on all pages: \texttt{muse-glimmer:30b}} & 0.959 & 0.748 & 0.214 & 100 & 10.96 & 10.85 \\
\multicolumn{3}{@{}l}{SVLM on all pages: \texttt{gpt-5.6-sol}}      & 0.966 & 0.791 & 0.259 & 100 & 1.89 & 22.90 \\
\multicolumn{3}{@{}l}{Stage~1 alone: best filter, $m=2\%$}                     & 0.952 & 0.739 & 0.210 & 8.3 & 0.84 & 0 \\
\multicolumn{3}{@{}l}{Stage~1 alone: direct filter, $m=2\%$}                     & 0.910 & 0.562 & 0.106 & 17.5 & 0.24 & 0 \\
\multicolumn{3}{@{}l}{Stage~1 alone: smallest filter, $m=2\%$}                     & 0.888 & 0.500 & 0.084 & 22.1 & 0.24 & 0 \\
\bottomrule
\end{tabular}
\end{table}

\begin{table}[!tbp]
\centering
\footnotesize
\setlength{\tabcolsep}{2.5pt}
\caption{Further cascades on Putra, with the same columns as \Cref{tab:res-cascade}: small \Glspl{SVLM} that fit a 16\,GB GPU, the proprietary filter (Jev with S1, via API) and \texttt{d3:27b} as Stage~2 (text only, A100, cost not priced, n/a). Bold: best value per column among the cascades.}
\label{tab:res-cascade-more}
\begin{tabular}{@{}lllcccccc@{}}
\toprule
 & & & \multicolumn{3}{c}{F1-Score} & Sent & Hours & Cost \\
 & & & \multicolumn{3}{c}{at phishing share} & (\%) & & (\$) \\
\cmidrule(lr){4-6}
Stage 1 filter & Rule & Stage 2 & 49.3\% & 10\% & 1\% & at 1\% & at 1\% & at 1\% \\
\midrule
\multicolumn{9}{@{}l}{\emph{SVLM that fits a 16\,GB GPU as Stage~2}} \\
Best & $m=2\%$ & \texttt{gemma4:12b} & 0.966 & 0.826 & 0.314 & 8.3 & 1.57 & 0.72 \\
Best & bal. & \texttt{gemma4:12b} & 0.965 & 0.873 & 0.420 & \textbf{4.7} & 1.25 & \textbf{0.41} \\
Best & $m=2\%$ & \texttt{qwen3.5:9b} & 0.963 & 0.821 & 0.309 & 8.3 & 1.70 & 0.86 \\
Best & bal. & \texttt{qwen3.5:9b} & 0.961 & 0.862 & 0.399 & \textbf{4.7} & 1.33 & 0.49 \\
Direct & $m=2\%$ & \texttt{gemma4:12b} & 0.946 & 0.705 & 0.182 & 17.5 & 1.78 & 1.52 \\
\midrule
\multicolumn{9}{@{}l}{\emph{Proprietary filter (Jev with S1, via API)}} \\
Proprietary & $m=2\%$ & \texttt{gemma4:31b} & 0.947 & 0.716 & 0.191 & 16.2 & 2.35 & n/a \\
Proprietary & $m=2\%$ & \texttt{muse-glimmer:30b} & 0.956 & 0.774 & 0.246 & 16.2 & 1.80 & n/a \\
Proprietary & $m=2\%$ & \texttt{gpt-5.6-sol} & 0.960 & 0.807 & 0.288 & 16.2 & 0.34 & n/a \\
Proprietary & $m=2\%$ & \texttt{d3:27b} & 0.966 & 0.841 & 0.342 & 16.2 & \textbf{0.08} & n/a \\
\midrule
\multicolumn{9}{@{}l}{\emph{\texttt{d3:27b} as Stage~2}} \\
Best & $m=2\%$ & \texttt{d3:27b} & \textbf{0.969} & 0.881 & 0.437 & 8.3 & 0.86 & n/a \\
Best & bal. & \texttt{d3:27b} & 0.963 & \textbf{0.890} & \textbf{0.480} & \textbf{4.7} & 0.85 & n/a \\
Direct & $m=2\%$ & \texttt{d3:27b} & 0.968 & 0.855 & 0.370 & 17.5 & 0.29 & n/a \\
Smallest & $m=2\%$ & \texttt{d3:27b} & 0.963 & 0.874 & 0.426 & 22.1 & 0.30 & n/a \\
\midrule
\multicolumn{9}{@{}l}{\emph{References}} \\
\multicolumn{3}{@{}l}{SVLM on all pages: \texttt{gemma4:12b}}       & 0.925 & 0.592 & 0.117 & 100 & 8.76 & 8.67 \\
\multicolumn{3}{@{}l}{SVLM on all pages: \texttt{qwen3.5:9b}}       & 0.925 & 0.600 & 0.121 & 100 & 10.40 & 10.30 \\
\multicolumn{3}{@{}l}{\texttt{d3:27b} on all pages (A100)}           & 0.969 & 0.837 & 0.331 & 100 & 0.29 & n/a \\
\bottomrule
\end{tabular}
\end{table}

\FloatBarrier

\subsection*{Additional frozen Putra comparisons}
\label{app:frozen-comparisons}

At the 2\% miss target and 10\% phishing prevalence, the development results predict escalation of 16.8\% for the best filter and 24.5\% for the direct filter, compared with 15.5\% and 23.2\% on the frozen cascade subset. The best filter followed by \texttt{muse-glimmer:30b} reaches F1-Scores of 0.891 at 10\% prevalence and 0.448 at a projected 1\%, compared with 0.866 and 0.393 during development. The corresponding direct-filter cascade reaches 0.830 and 0.322 on the frozen subset. Across the evaluated operating points, SVLM cascades have final recall between 0.971 and 0.988. \texttt{gemma4:12b} gives F1-Scores 0.02--0.10 below \texttt{muse-glimmer:30b}, depending on prevalence and threshold (\Cref{tab:deploy-cascade}).

Paired comparisons on the escalated phishing pages show that \texttt{muse-glimmer:30b} detects every page detected by \texttt{d3:27b} and an additional 5--6 pages. \texttt{gemma4:12b} detects 6--7 additional pages and misses 1--2 detected by \texttt{d3:27b}. No phishing page is detected exclusively by \texttt{d3:27b} among the three models. These counts compare the models on the same escalated pages within each filter configuration.

\subsection*{Transfer from Putra to PhreshPhish}

\Cref{tab:res-transfer} compares unchanged Putra-fitted settings with fitting within PhreshPhish. The strategy and triage analyses in \ref{app:phreshphish-details} describe performance after refitting.

\FloatBarrier

\subsection*{Additional shift-monitoring results}
\label{app:monitoring-details}

The monitoring experiment applies the Putra-fitted settings to stored PhreshPhish outputs and evaluates fixed windows under the protocol in \Cref{sec:setup-shift}. For CatBoost at low prevalence, the 100\% detection rate with 500-page windows is accompanied by very few observed false alarms. At the balanced phishing share, 50-page windows suffice for the reported detection performance.

Jev with CatBoost differs from the open models. Its Kolmogorov--Smirnov monitor is weak at 1\% prevalence, whereas the escalation-rate monitor detects the shift in every 500-page window. The escalation-rate monitor otherwise produces more false alarms, reaching 74\% in large in-distribution windows for \texttt{clef-flash:9b} with CatBoost. Its control limits use an estimated reference escalation rate, and the observed false-alarm frequency exceeds the nominal 1\% level in this setting.

\section{Models used in the evaluation}
\label{app:models}

\Cref{tab:model-configurations} lists the identifiers and configuration of the open-weight decision models considered (\Cref{sec:method-models}). The Ollama tag is the local identifier of the model variant used in the experiments. Context is the \texttt{num\_ctx} setting in the local Modelfile. The blob hashes are the SHA-256 identifiers of the files referenced by the Modelfile's \texttt{FROM} instruction. A model may reference more than one blob, for example a separate vision component. They identify these files but not the complete Ollama package.

\begingroup
\footnotesize
\setlength{\tabcolsep}{3pt}
\renewcommand{\arraystretch}{1.25}

\begin{longtable}{
    >{\raggedright\arraybackslash}p{2.3cm}
    >{\raggedright\arraybackslash}p{1.2cm}
    >{\raggedright\arraybackslash}p{1.3cm}
    >{\raggedright\arraybackslash}p{3.4cm}
    >{\raggedright\arraybackslash}p{2.1cm}
    >{\raggedright\arraybackslash}p{3.2cm}
}
\caption{Model identifiers and configuration details.}
\label{tab:model-configurations}\\
\toprule
\textbf{Model (Ollama tag)} &
\textbf{Param.} &
\textbf{Context} &
\textbf{Blob SHA-256 hash(es)} &
\textbf{Licence} &
\textbf{Notes} \\
\midrule
\endfirsthead

\multicolumn{6}{c}%
{{\tablename\ \thetable{} (continued from previous page)}}\\
\toprule
\textbf{Model (Ollama tag)} &
\textbf{Param.} &
\textbf{Context} &
\textbf{Blob SHA-256 hash(es)} &
\textbf{Licence} &
\textbf{Notes} \\
\midrule
\endhead

\midrule
\multicolumn{6}{r}{Continued on next page}\\
\endfoot

\bottomrule
\endlastfoot

Nimble v3
(\texttt{nimble-v3:9b})
&
9B
&
32,768
&
\texttt{\seqsplit{9386bcbb10011662be9033857f00c02d9e19d2b72f6a37cbbb086b098e3bb869}}
&
CC BY-NC 4.0, Apache 2.0 text also included
&
Bespoke-Nimble-9B-v3, adapter merged with Qwen/Qwen3.5-9B. Quantisation not specified in the local tag or Modelfile. \\

D3 4B
(\texttt{d3:4b})
&
4.84B
&
4,096
&
\texttt{\seqsplit{bea9ace37fcca311cf7fa973bfd2b37b1599d771bed23639416a7d73109d5eda}}
\newline
\texttt{\seqsplit{3441fc8ecdd234496c06cd95ade5570e56eadd969aae11b9d4c3f83e03066cc1}}
&
Apache 2.0
&
Qwen3.5-based decision model, Q8\_0 variant. Supports text and images. \\

D3 27B
(\texttt{d3:27b})
&
26.9B
&
4,096
&
\texttt{\seqsplit{497a0244294a9f2634b3b3fc96f0b9c1662d1c546a4b1642051b292430823ec7}}
\newline
\texttt{\seqsplit{ccbd9fead22c274ba2e2be002e4ffb0de9c0b04dd77245972ba2cd8e4fb92761}}
&
Apache 2.0
&
Q8\_0 variant listed in the model library. Run on an A100, as it does not fit into the memory of the T4. \\

Tev1 4B
(\texttt{tev1:4b})
&
4.33B
&
8,192
&
\texttt{\seqsplit{50696f76ca4ee208f01de2727a48eedabbf2f4c1ed6da7e2b8626e37baace809}}
&
Apache 2.0, plus MIT licence text for open-jev
&
Together AI model, Qwen3.5-based, Q8\_0 variant. \\

Clef Flash 9B
(\texttt{clef-flash:9b})
&
9.08B
&
16,384
&
\texttt{\seqsplit{d7c352faf1bdd9ea24d0b9347e8eb1eb4bbadeff6c02383bf750215a74f2f1f1}}
\newline
\texttt{\seqsplit{a98ed89767816b8505e126904c4f9102976d35c88321d9deb97ac67d1626d143}}
&
Not recorded
&
Cloudflare model, Qwen3.5-based, Q8\_0 variant. Supports text and images. \\

D1 3B
(\texttt{d1:3b})
&
2.7B
&
16,384
&
\texttt{\seqsplit{2f0942d5a5f64cf69c3356d2be439b71644b1f0eb3a580912a5a0179eeaba77d}}
\newline
\texttt{\seqsplit{485cee0b3d7a1784c7643eb44672a680b3baee25b2bf312cd87dffd5243eb6b3}}
&
Not recorded
&
Liquid AI LFM2.5-VL-based model, Q8\_0 variant. Supports text and images. \\

Kev 9B
(\texttt{kev:9b-q8\_0})
&
8.96B
&
73,728
&
\texttt{\seqsplit{2c70c1e87b8678deb325e73c269e0644decc406a16c15e04a314aa387f0c4625}}
&
Apache 2.0
&
Jared Palmer model, Qwen3.5-based, Q8\_0 variant. \\

\end{longtable}
\endgroup

\section{Additional methodological and evaluation details}
\label{app:protocol-details}

\subsection{Dataset preparation and page representation}
\label{app:data-preparation}

Putra's phishing pages primarily concern brand impersonation, including deceptive URLs and subdomains, IP-based URLs, urgent language and cloned page designs. Approximately two-thirds of its pages are in English, with most remaining pages in other European languages and a smaller number in Asian languages. Following Goldenits et al.~\cite{goldenits2026svlm}, cleaning removes fully black or white screenshots and 46 websites with missing HTML or screenshot files. The removals are distributed evenly across classes and languages. The resulting 8{,}792 pages are split by class, HTML length and language into the subsets in \Cref{tab:study-data}. PhreshPhish was last updated in February 2026 --- 83\% of its pages are in English, and its 52 languages and broader collection cover more varied phishing methods~\cite{dalton2025phreshphish}.

\paragraph{JSON preprocessing}
\label{app:preprocessing}
The deterministic report schema records page metadata (title, meta tags and favicon); forms, submission targets and input fields, marking password, sensitive and hidden fields; resources loaded from the page's own host and from external hosts; script summaries; and visible text. Each script is replaced by its length, character entropy and indicators for functions such as \texttt{eval} and \texttt{atob}. Inline styles, embedded base64 media and boilerplate markup are discarded. The report is filled in priority order---forms, hosts, metadata, scripts and visible text---until the 1{,}000-token budget is reached. The URL and report form the decision-model state. This uses the same text representation as the earlier SVLM evaluation, where the reports improved F1-Score over full HTML while reducing runtime and context requirements~\cite{goldenits2026svlm}.

\subsection{Question-design rationale}
\label{app:question-design}

The framework of Alkhalil et al.~\cite{alkhalil2021phishing} distinguishes psychological deception, including spoofed sites that use legitimate trademarks and logos, from technical subterfuge such as malware-based phishing, content injection and URL or HTML obfuscation. These elements motivate the five indicator groups in \Cref{tab:indicators}. The questions refer to observable forms, hosts, script summaries and visible text, and name no specific hosting service, brand or attack sequence. \ref{app:questions} preserves their exact wording.

The interface permits changes to instructions, question type, option names and descriptions, and the questions included in a request~\cite{typesafe2026jev}. Prior work reports sensitivity to these choices~\cite{sharma2026typedbench,typesafe_not_errorfree2026,iia_jev2026,jevtom2026}. S1 uses positive phrasing because TypedBench reported a 23-percentage-point loss for Jev on a negated phishing-email paraphrase~\cite{sharma2026typedbench}. Its yes criterion includes malicious content injected into otherwise legitimate sites and harmful requests expressed in text, since script-generated forms may be absent from the report. Its no criterion checks consistency between the page's identity, domain, forms, downloads and data requests.

S2 adds an explicit insufficient-evidence option for reports of empty, parked, loading or cloaked pages. Its criterion excludes sparse pages that nevertheless request sensitive data, prompt a suspicious download or impersonate an organisation. The option names are self-explanatory and fixed: studies report that names can dominate their definitions and that adding options can redistribute probabilities~\cite{typesafe_not_errorfree2026,labels_override2026,iia_jev2026}. TypedBench also found that offering an abstention option affected behaviour on out-of-scope inputs~\cite{sharma2026typedbench}. These considerations motivate the complete S2 strategy; the comparison does not isolate each choice separately.

S3's indicators cover brand--domain mismatch and resources from the claimed brand; urgency and rewards; sensitive-data requests, single-step entry pages and off-domain form targets; misleading brand placement in URLs, unusual URL structure and third-party or IP hosting; and script obfuscation or download prompts. TypedBench used related decomposition for phishing emails~\cite{sharma2026typedbench}. Evidence on asking questions together is mixed: TypedBench found little effect on Jev, whereas related-question cues contributed strongly in Jev-ToM~\cite{sharma2026typedbench,jevtom2026}. Comparing S1 with the co-asked S3 verdict tests this effect on websites; combining the indicator probabilities with a classifier tests a separate use of those outputs.

\subsection{Alternative triage rules and sensitivity analyses}
\label{app:triage-protocols}

\paragraph{Two-sided band search}
For each possible escalation share, we search bands $[l,h)$ containing the selected classification cut-off $t$ and retain the band with the fewest incorrect labels among pages resolved by Stage~1. This gives an empirical frontier between escalation and retained-label accuracy. We report the share resolved at accuracy targets of 95\% and 99\%, and the retained labels when 20\% of pages are escalated. Because the bands are optimised on the evaluation pages in Phase~A, the frontier describes exploratory achievable trade-offs on those pages.

The $2\times3$ confusion matrix records true class against benign verdict, phishing verdict and escalation. Escalated pages are reported separately from errors among Stage~1's benign and phishing verdicts. From it we obtain retained-label accuracy, phishing prevalence among escalated pages, and the accuracy that the stand-alone cut-off would achieve on those escalated pages. The latter is a comparison for Stage~2 on the selected subset, not a prediction that its errors are independent of Stage~1.

\paragraph{Release-only operating points}
We evaluate miss targets of 1\%, 2\% and 5\% at observed prevalence and at projected phishing shares of 10\% and 1\%. In addition, we report the minimum empirical phishing miss rate needed to make escalated traffic contain at least 20\% or 25\% phishing. These enrichment operating points describe the trade-off between releasing phishing and changing the second-stage workload; they do not imply that performance measured on balanced data transfers unchanged to the escalated subset. For the highest-F1 Stage~1 filter in Phase~B, we also evaluate a threshold that yields at least 20\% phishing among escalated pages at a projected phishing prevalence of 1\%.

\paragraph{Two-sided triage at low prevalence}
We also choose the lowest upper threshold $h$ whose projected phishing-label precision reaches 90\% or 95\% at prevalence 10\% or 1\%, using \Cref{eq:ppv}. For a target precision $q$, the required rate satisfies
\[
\mathit{FPR}\leq\frac{\mathit{TPR}\,\pi(1-q)}{q(1-\pi)}.
\]
At 1\% prevalence and 90\% precision, the maximum permissible FPR is 0.112\%, even if TPR is 1. One false alarm among the 1{,}334 benign development pages corresponds to 0.075\%. We additionally substitute a one-sided 95\% Clopper--Pearson upper bound for FPR in the precision calculation~\cite{clopper1934use}. Even zero false alarms on 1{,}334 benign pages gives an upper bound of 0.224\%, illustrating the limited statistical support for such stringent precision targets. These pointwise bounds do not account for selecting a threshold on the same observations. Per-class score distributions accompany this analysis.

\paragraph{S2 three-way decisions}
Each Choice response has a confidence $c$. For five of the seven open-weight models, $c=(p_{\max}-1/3)/(1-1/3)$, where $p_{\max}$ is the largest option probability. For \texttt{d3:4b} and \texttt{d3:27b}, confidence is one minus normalised entropy, $c=1-H(p)/\ln3$. We compare: (i) the most probable option, escalating insufficient-evidence responses; (ii) the same rule with additional escalation when $c<0.25$; and (iii) a band on the phishing probability, escalating at most as many pages as rule~(i). Under the linear confidence definition, $c\ge0.25$ corresponds to $p_{\max}\ge0.5$. Rule~(i) has no fitted confidence parameter. \ref{app:s2rules} reports the results.

\subsection{Serving configurations and baseline models}
\label{app:model-serving}

Open-weight decision models are served locally through Ollama on Google Colab. Their parameter counts range from 2.7 to 26.9 billion. Most use Qwen3.5 backbones; \texttt{d1:3b} uses LFM2.5-VL. The evaluated variants use \texttt{Q8\_0}, except \texttt{nimble-v3:9b}, whose local tag and Modelfile do not specify quantisation. Memory requirements are 3.7\,GB for \texttt{d1:3b}, 4--6\,GB for the 4b models, 9--10\,GB for the 9b models and 29--30\,GB for \texttt{d3:27b}. The last runs on an A100 rather than the 16\,GB T4.

Model identification uses the Ollama tag and the local Modelfile obtained through \texttt{ollama show --modelfile <tag>}, including referenced blob hashes, the \texttt{num\_ctx} context setting and included licence text. Parameter counts, quantisation and descriptions are taken from the model-library entry where not specified locally. The hashes identify referenced weight files, rather than the complete serving package. \Cref{tab:model-configurations} records these details. Most recorded model licences are Apache-2.0; \texttt{nimble-v3:9b} includes a CC BY-NC 4.0 restriction.

\paragraph{Generative baselines}
\label{app:baseline-configurations}
The reused Putra baselines comprise \texttt{gemma4:12b}, \texttt{gemma4:31b}, \texttt{qwen3.5:9b}, \texttt{qwen3.6:35b}, \texttt{muse-\allowbreak{}glimmer:30b} and \texttt{mistral-\allowbreak{}small3.2:24b}, together with \texttt{gpt-5.6-sol} and \texttt{claude-\allowbreak{}opus-4.8}~\cite{goldenits2026svlm}. Their inputs are the JSON report, screenshot or both. The PhreshPhish baselines are the three best SVLMs evaluated on the same 2{,}500 pages with the JSON report. Local SVLMs use Ollama with \texttt{Q4\_K\_M} quantisation, temperature 0, top-k 1 and top-p 0, returning a label, a score from 0 to 9 and a short explanation. The original prompt is retained for cascade evaluation.

\subsection{Secondary runtime analysis}
\label{app:runtime-analysis}

We relate per-page runtime to summary length using Pearson and Spearman correlations and the slope of a linear fit in seconds per 1{,}000 characters. Mean runtime is also plotted against F1-Score. To separate additional questions from longer instructions, we pool a model's requests across strategies and regress runtime on prompt length, question count (one for S1 and S2; thirteen for S3), and an indicator for S2's Choice format.

The page summary is identical across strategies, while instructions contain 1{,}403, 1{,}952 and 3{,}723 characters for S1, S2 and S3, respectively. Prompt length is summary length plus the relevant instruction length. Variation in page length within strategies identifies the prompt-length slope. The question-count term attributes the remaining S3--S1 runtime difference to additional questions. This interpretation assumes that instruction characters have the same processing cost as page characters. We also report the estimate obtained by attributing the entire S3--S1 difference to the additional questions, without subtracting a contribution for longer instructions. The study does not independently vary instruction length and question count to test the assumption.

\subsection{Frozen evaluation configurations}
\label{sec:method-phaseC}

The frozen evaluation uses \texttt{clef-flash:9b} with S3 CatBoost (the best filter) and \texttt{d3:4b} with S1 (the direct filter), following \Cref{sec:setup-fitting,sec:setup-shift}. They represent indicator-based and direct-verdict scoring on local models that fit within 16\,GB. CatBoost is fitted on all 2{,}632 development pages. The release thresholds are 0.111 and 0.266 for the best filter and 0.132 and 0.299 for the direct filter at the respective 1\% and 2\% miss targets. These settings are fixed before holdout evaluation.

Stage~1 is evaluated on all 6{,}154 available holdout pages. Full cascades use the 3{,}460-page subset containing 3{,}114 benign and 346 phishing pages (\Cref{tab:study-data}). At prevalence $\pi$, any release-only rule meeting miss target $m$ must escalate at least $(1-m)\pi$ of all pages, corresponding to the phishing pages that reach Stage~2.

The second stages are \texttt{gemma4:12b}, \texttt{muse-glimmer:30b} and \texttt{d3:27b}, representing a smaller SVLM, the strongest screenshot-assisted SVLM on Putra and the strongest text-only decision model. \texttt{gemma4:12b} fits within 16\,GB but is measured on an NVIDIA L4 with 24\,GB because of T4 runtime constraints. The larger models run on an A100. Stage~1 also runs on an L4 for the frozen evaluation. Cascade runtime estimates retain the development T4 measurements for Stage~1, as specified in \Cref{sec:setup-runtime}. Within each filter configuration, all second stages are evaluated on the same escalated pages.

\subsection{Sample size for the conservative recovery rule}
\label{app:recovery-bound}

For a fixed rule evaluated on $n_p$ independent phishing examples with zero misses, the one-sided 95\% Clopper--Pearson upper bound is $1-0.05^{1/n_p}$. It is below a miss target $m$ when
\[
n_p>\frac{\ln(0.05)}{\ln(1-m)}.
\]
This requires approximately 300 phishing examples for $m=1\%$ and 150 for $m=2\%$. The labelled samples in the recovery study are balanced, so the corresponding total sample sizes are 600 and 300 pages. These calculations describe the binomial bound; they do not by themselves establish a guarantee for an adaptively selected threshold or a classifier fitted on the same examples. \Cref{sec:setup-shift} distinguishes the conservative selection rule from its measured performance on the remaining pages.

\subsection{Statistical evaluation details}
\label{app:statistical-procedures}

\paragraph{Calibration}
Reliability diagrams use ten equal-count bins~\cite{vancalster2019calibration}, while ECE uses ten equal-width bins~\cite{guo2017calibration}. Calibration analysis is restricted to final phishing probabilities because the S3 indicators have no individual ground-truth annotations.

\paragraph{Paired comparisons and uncertainty}
Strategies are compared on the same pages using prediction agreement, paired 95\% bootstrap intervals for F1-Score differences and McNemar's exact test. Models are also compared with Jev and the strongest model within each strategy. McNemar p-values are Holm-corrected over the comparisons. Phase~A bootstrap intervals hold the selected threshold fixed and exclude uncertainty from threshold selection. For frozen filters, Clopper--Pearson intervals quantify uncertainty in the phishing release rate~\cite{clopper1934use}. Statistical support for a population miss rate below the target is assessed using the interval's upper limit.

\paragraph{Feature importance}
For S3, permutation importance measures the drop in ROC AUC when one indicator's values are shuffled on the held-out fold.

\paragraph{Prevalence weighting}
The prevalence calculation varies class proportions while preserving the observed class-conditional rates. Phase~C directly evaluates the 10\% Putra traffic mix and projects its per-class rates to a 1\% phishing share.

\end{document}